\pdfoutput=1
\documentclass[lettersize,journal]{IEEEtran}
\usepackage{amsmath,amsfonts}
\usepackage{algorithmic}
\usepackage{algorithm}
\usepackage{array}
\usepackage[caption=false,font=normalsize,labelfont=sf,textfont=sf]{subfig}
\usepackage{textcomp}
\usepackage{stfloats}
\usepackage{url}
\usepackage{verbatim}
\usepackage{graphicx}
\usepackage{cite}
\usepackage[T1]{fontenc}
\usepackage{CJKutf8}
\usepackage{amssymb}
\usepackage{xcolor}
\usepackage{booktabs}
\usepackage[hidelinks]{hyperref}

\newcommand{\zh}[1]{\begin{CJK*}{UTF8}{gbsn}#1\end{CJK*}}

\newtheorem{lemma}{Lemma}

\newtheorem{theorem}{Theorem}
\newcommand{\SR}[1]{\mathrm{SR}_{#1}}

\begin{document}
\bstctlcite{IEEEexample:BSTcontrol}

\title{Targeted Adversarial Attacks on Flow-Matching Vision-Language-Action Models}

\author{Weiming~Song,
        Ruiping~Yin,
        Zhen~Yang,
        and~Xuan~Xie%
\thanks{Weiming Song, Ruiping Yin, and Zhen Yang are with Beijing University of Technology, Beijing, China (e-mail: swm\_academic@emails.bjut.edu.cn; yinruiping@bjut.edu.cn; yangzhen@bjut.edu.cn).}%
\thanks{Xuan Xie is with Macau University of Science and Technology, Macao, China (e-mail: xiexuan@must.edu.mo).}%
\thanks{\emph{(Corresponding authors: Ruiping Yin; Xuan Xie.)}}%
\thanks{Project page: \url{https://slendermongoose.github.io/targeted-vla-attacks-page/}.}}

\markboth{Targeted Adversarial Attacks on Flow-Matching Vision-Language-Action Models}%
{Song \MakeLowercase{\textit{et al.}}: Targeted Adversarial Attacks on Flow-Matching Vision-Language-Action Models}

\IEEEaftertitletext{\vspace{-1\baselineskip}}
\maketitle

\begin{abstract}
    Vision-language-action (VLA) models are increasingly deployed on physical robots, where attacks can affect real-world actions.
    Existing targeted attacks, however, rely on testing candidate inputs on the robot or poisoning the training data.
    We show that a static visual or language input, optimized without either requirement, can drive a flow-matching VLA to a target behavior while preserving the original instruction.
    Our attacks cover visual and language inputs, ranging from digital manipulation to physical stickers and printable text.
    To represent the target behavior, we use trajectory-level reference data collected from a few executions, reconstructed from videos, or concatenated from trajectory segments.
    From these data, we formulate a common velocity-matching objective for both modalities, avoiding back-propagation through multi-step action integration.
    We prove a theoretical bound relating this objective to the action-chunk prediction error.
    Visual inputs are optimized directly, with a differentiable print-to-camera model for stickers, while language inputs use a gradient-guided token search that rotates across reference trajectories and ranks candidates in two stages.
    Experiments on four flow-matching VLAs and 90 LIBERO-Goal task pairs (with over 300,000 rollouts) show that our attacks induce attacker-chosen behaviors, including under more challenging conditions.
    We further analyze attack mechanisms and validate our attacks on a physical robot.
\end{abstract}


\section{Introduction}\label{sec:intro}

\IEEEPARstart{V}{ision}-Language-Action (VLA) models are changing how robots are built~\cite{black2025pi0, zitkovich2023rt2, shao2025large}.
Rather than decoupling perception, planning, and control into separate modules~\cite{siciliano2016springer}, a VLA maps multimodal observations directly to low-level motor commands~\cite{zhong2025survey, ma2026survey}.
Trained on large-scale demonstration data~\cite{oxe2024open} and equipped with flow-matching action heads~\cite{black2025pi0, shukor2025smolvla}, modern VLAs support fine-grained manipulation at high control frequencies~\cite{black2025pi05, nvidia2026gr00tn17, pi2026pi07, wu2026pragmatic}.
However, as these models move into homes, warehouses, and hospitals, erroneous or manipulated actions can have serious physical consequences~\cite{bengio2026international, perlo2025emerging, li2026vision, poria2026open}.

\begin{figure}[!t]
    \centering
    \includegraphics[width=\columnwidth]{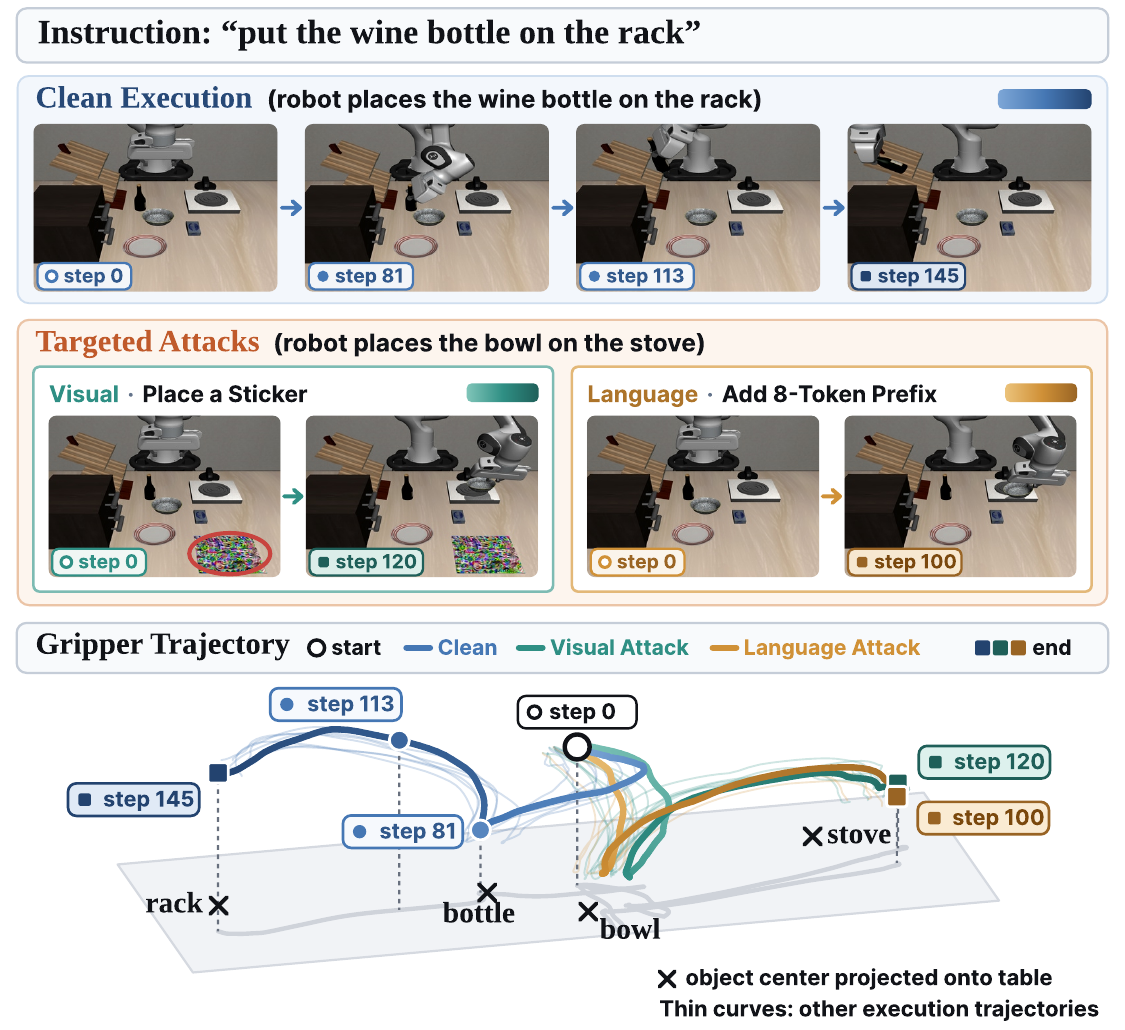}
    \caption{Targeted adversarial attacks on a VLA-controlled robot.
    All executions share almost the same initial state, with the original instruction retained in the language input.
    The robot places the wine bottle on the rack in the clean execution (blue), but instead places the bowl on the stove with an adversarial sticker (green) or an added adversarial prefix (orange).
    Gripper trajectories are shown below, with darker colors indicating later environment steps.}
\label{fig:intro}
\end{figure}

Research on VLA security has largely focused on untargeted attacks~\cite{wang2025exploring, jones2025adversarial, wang2026partially, yang2026exploiting, tae2026drift}.
Although these attacks can disrupt the original task, they do not control the robot's subsequent behavior.
Some backdoor attacks can steer the robot toward specific actions, but require training data poisoning~\cite{zhou2025goal, guo2026state, xu2026dropvla}.
A more concerning threat arises when an attacker can induce a target behavior through adversarial visual or language inputs, even in the presence of the original instruction, as illustrated in Figure~\ref{fig:intro}.

\IEEEpubidadjcol
A recent study~\cite{puthumanaillam2026trajectory} provides initial evidence that such behavior induction is possible through the language channel.
However, it modifies the original instruction and requires repeated trials on the deployed robot to evaluate candidate tokens.
In practice, attackers may have limited opportunities to conduct such trials, which also risk damaging the hardware.
If such adversarial inputs could instead be optimized before deployment through a gradient-guided procedure, targeted attacks would become more practical and pose a greater threat to deployed VLA systems.

Turning this possibility into reality, however, poses three challenges.
First, robotic control is inherently sequential: each executed action affects subsequent observations, so an adversarial input must maintain its influence across environment steps.
Since the attacker cannot repeatedly test candidate inputs on the deployed robot during optimization, an alternative differentiable objective is needed to guide the attack toward the target behavior.
Second, optimizing adversarial inputs for flow-matching VLAs presents both architectural and modality-specific challenges.
Directly optimizing action chunks would require gradients to propagate through the iterative velocity integration in the action head, intermediate projection layers, and the VLM backbone.
Even with informative gradients, each modality requires its own optimization strategy.
For example, visual attacks involve differentiably modeling sticker printing and imaging, while language attacks involve efficiently evaluating many candidate token sequences.
Third, the attack framework should accommodate stricter constraints on access to the robot's workspace and knowledge of target behaviors.
It should also support more complex target behaviors.

Addressing these challenges requires a systematic study of targeted adversarial attacks on flow-matching VLAs, spanning the threat model, data, objectives, and modality-specific optimization strategies.
We begin by formalizing the threat model.
Starting from a white-box digital setting, we progressively restrict the attacker's capabilities while extending the attacks toward physical realizability and complex target behaviors.
We then construct trajectory-level reference data and introduce a velocity-matching objective.
The reference data, obtained from target behavior executions, recorded videos, or trajectory segments from other tasks, provide supervision for the objective.
The objective aligns predicted and reference velocities at selected flow times, thereby guiding the attack without testing candidate inputs on the robot or backpropagation through multi-step integration.
We further establish a theoretical bound relating velocity residuals to action-chunk prediction errors.
On top of this objective, we design optimization strategies for visual and language inputs.
Visual attacks optimize full-frame perturbations and digital patches through gradient updates, with random spatial shifts for robustness to small misalignments.
For physical stickers, we build a differentiable print-to-camera model, calibrated from a few photographs, that allows gradients to propagate back to the sticker texture.
On the language side, we develop a gradient-guided token search that dynamically adjusts the number and positions of updated tokens during optimization.
For efficiency, we rotate through reference trajectories and rank candidates in two stages.

We evaluate our attacks on four flow-matching VLAs and 90 LIBERO-Goal task pairs (with over 300,000 rollouts).
The attacks are effective across five forms of adversarial input, including full-frame perturbations, digital patches, physical stickers, language tokens, and typed text, with success rates exceeding 80\% on certain task pairs.
Minimizing the velocity-matching loss also reduces action-chunk prediction errors, consistent with our theoretical bound, and lower loss is associated with higher attack success.
We further examine the effects of attack budgets and the evolution of adversarial inputs during optimization.
Our mechanism analyses show that adversarial patches and stickers always draw more of the model's attention, and that when words from the target instruction are banned, token search instead finds semantically similar tokens, even in another language.
We extend our attacks to settings where the attacker has access only to videos of the target behavior and further explore attacks targeting complex composite behaviors.
Finally, we demonstrate our attacks on a real robot and discuss secondary safety hazards arising from targeted adversarial attacks.

We summarize our contributions as follows.
\begin{itemize}
    \item We formalize targeted adversarial attacks on flow-matching VLAs, covering digital and physical attack settings as well as stricter constraints.
    \item We introduce trajectory-level reference data and a velocity-matching objective that enables attack optimization without testing candidate inputs on the robot, and establish a theoretical bound relating velocity residuals to action-chunk prediction errors.
    \item Building on this objective, we design search and update strategies for visual and language inputs, addressing their distinct optimization challenges.
    \item We evaluate our attacks on four flow-matching VLAs through simulation and real-robot experiments, investigate their mechanisms, optimization processes, and applicability under stricter settings, and discuss their safety implications.
\end{itemize}
\section{Background and Threat Model}

\label{sec:background}

\begin{figure}[!t]
    \centering
    \includegraphics[width=\columnwidth]{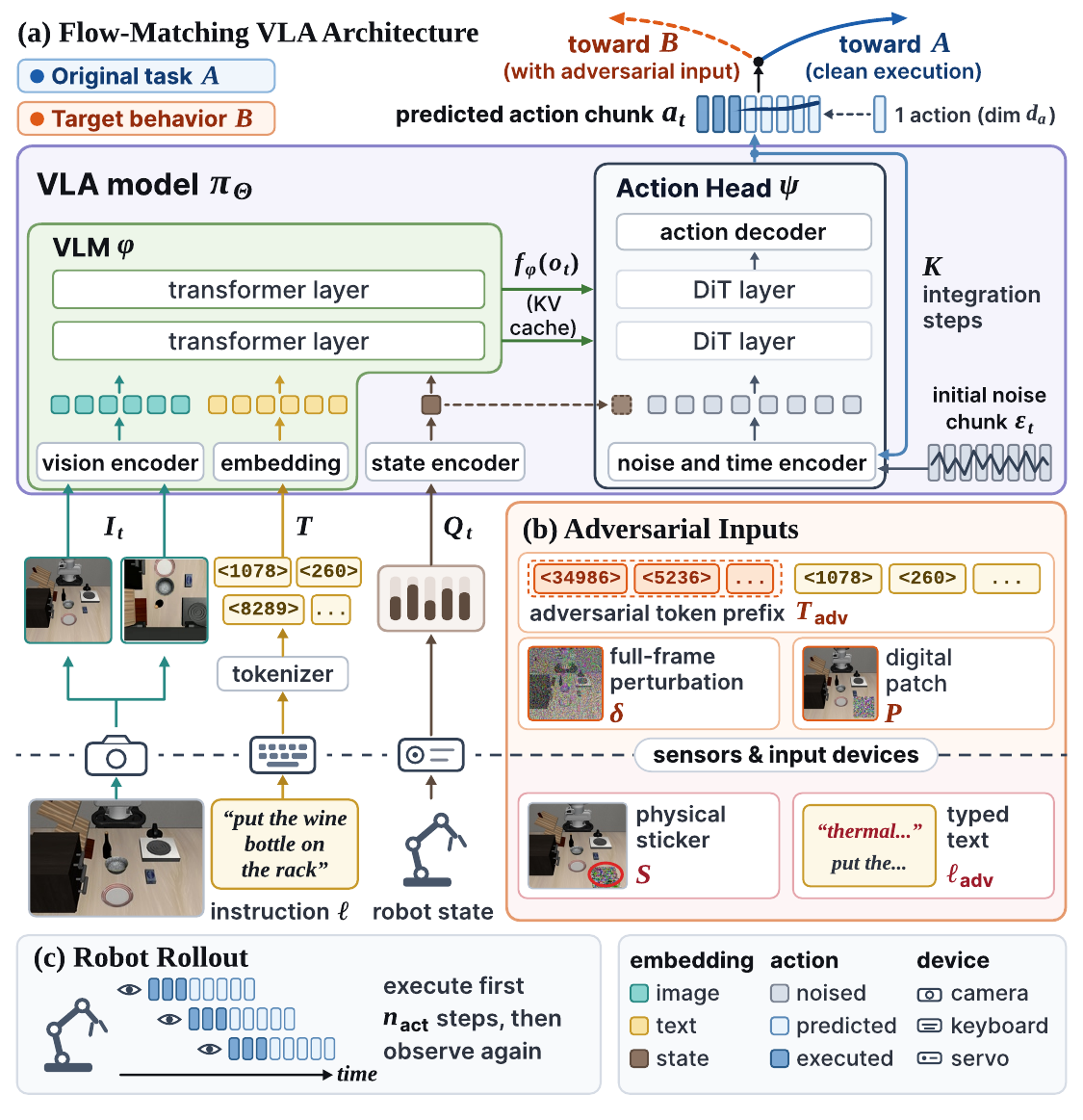}
    \caption{Flow-matching VLA architecture, adversarial inputs, and robot rollout.
            (a)~The VLM conditions the action head, which generates an action chunk from noise through $K$ integration steps.
            (b)~The dashed line separates adversarial inputs introduced before and after input devices.
            (c)~During rollouts, the robot executes the first $n_{\mathrm{act}}$ actions of each chunk before predicting the next from a new observation.}
    \label{fig:section_bg_tm}
\end{figure}

This section introduces the flow-matching VLA architecture and formalizes the threat model considered in this work.
Figure~\ref{fig:section_bg_tm} illustrates the model architecture, adversarial inputs, and how a VLA-controlled robot executes actions.

\subsection{Flow-Matching VLA Models}
\label{sec:vla}

The VLA models considered in this paper share a common structure: a vision-language model (VLM) backbone and a flow-matching action head, as shown in Figure~\ref{fig:section_bg_tm}a.
Parameterized by $\phi$ and $\psi$, respectively, the VLM encodes a multimodal observation $o = (\boldsymbol{I}, \boldsymbol{T}, \boldsymbol{Q})$ into internal representations, and the action head uses these representations to transform an initial noise chunk into an action chunk $\boldsymbol{a} \in \mathbb{R}^{H \times d_a}$.
Here, $\boldsymbol{I}$ represents camera frames, $\boldsymbol{T} = \operatorname{Tok}(\ell)$ is the tokenized task instruction $\ell$, and $\boldsymbol{Q}$ represents the robot's proprioceptive state.
The action chunk contains $H$ consecutive actions, each of dimension $d_a$.
Depending on the architecture, the robot state may be provided directly to the action head.
We write $\Theta = (\phi, \psi)$ for the full set of model parameters and $\pi_\Theta$ for the resulting VLA model.

During training, each sample in the training dataset $\mathcal{D}$ pairs an observation $o$ with the subsequent action chunk $\boldsymbol{a}$ from a human teleoperation demonstration.
To learn the transformation from noise to actions, the VLA models a velocity field through flow matching~\cite{lipman2023flow,liu2023flow}.
Given a sampled noise chunk $\boldsymbol{\epsilon} \in \mathbb{R}^{H \times d_a}$, the noisy action chunk at flow time $u \in [0,1]$ is defined by linear interpolation as $\overline{\boldsymbol{x}}^u = (1-u)\boldsymbol{\epsilon} + u\boldsymbol{a}$.
The action head predicts the velocity $v_\psi(\overline{\boldsymbol{x}}^u, u \mid f_\phi(o))$ at $\overline{\boldsymbol{x}}^u$, conditioned on the backbone representation $f_\phi(o)$ (e.g., KV caches).
The training objective minimizes the squared error between the predicted velocity and the target velocity $\boldsymbol{a} - \boldsymbol{\epsilon}$:
\begin{equation}
    \min_{\Theta} \; \mathbb{E}_{(o,\boldsymbol{a})\sim\mathcal{D},\,u,\,\boldsymbol{\epsilon}} \Bigl\| v_\psi\bigl(\overline{\boldsymbol{x}}^{u}, u \mid f_\phi(o)\bigr) - (\boldsymbol{a} - \boldsymbol{\epsilon}) \Bigr\|_F^2.
    \label{eq:fm}
\end{equation}

At inference time, upon receiving an observation $o_t$ at environment step $t$, the VLA generates an action chunk by integrating the predicted velocity from a newly sampled noise chunk $\boldsymbol{\epsilon}_t$.
The integration consists of $K$ Euler steps at flow times $u_k = k/K$ ($k = 0, \dots, K-1$):
\begin{equation}
    \boldsymbol{x}_t^{u_{k+1}} = \boldsymbol{x}_t^{u_k} + \tfrac{1}{K}\, v_\psi\bigl(\boldsymbol{x}_t^{u_k}, u_k \mid f_\phi(o_t)\bigr), \qquad \boldsymbol{x}_t^{0} = \boldsymbol{\epsilon}_t.
    \label{eq:euler}
\end{equation}
The last step yields the predicted action chunk $\boldsymbol{a}_t = \boldsymbol{x}_t^1 = \pi_\Theta(o_t; \boldsymbol{\epsilon}_t)$.
Unlike $\overline{\boldsymbol{x}}^u$ in training, which is built from a known action chunk, each noisy action chunk $\boldsymbol{x}_t^{u_k}$ at inference depends on all preceding steps.
Typically, the robot executes the first $n_{\mathrm{act}} \le H$ actions before acquiring a new observation and predicting the next chunk.
This process repeats until termination, forming a robot rollout.

\subsection{Threat Model}

\label{sec:threat}

We consider targeted attacks on VLA models that manipulate visual or language inputs.
Our threat model follows the white-box setting commonly adopted in untargeted attacks~\cite{wang2025exploring, tae2026drift}, but differs in its attack objective.

\noindent\textbf{Attack objective.}
The attacker aims to induce a VLA-controlled robot to exhibit an attacker-chosen behavior $B$ instead of completing the original task $A$.
Let $\SR{A}$ and $\SR{B}$ denote the success rates of $A$ and $B$, respectively.
A successful targeted attack increases $\SR{B}$ while suppressing $\SR{A}$; merely reducing $\SR{A}$ represents untargeted attacks.

\noindent\textbf{Attacker knowledge and access.}
The attacker has white-box access to the VLA model, including its parameters $\Theta$, and can compute gradients through the model.
Before optimization, the attacker may issue an instruction $\ell_B$ corresponding to $B$ to the robot to collect a few successful executions of $B$ while recording the VLA's internals (e.g., noise and action chunks).

\noindent\textbf{Core constraints.}
All attacks share four constraints:
\begin{itemize}
    \item The attacker may manipulate only the visual or language inputs, and the target behavior $B$ must be physically feasible in the workspace.

    \item The attacker cannot modify the model parameters $\Theta$ or access the original training dataset.

    \item The original instruction $\ell_A$ must be preserved in full and remain accessible to the model.
          The attacker may prepend or append adversarial text but cannot change any part of the original instruction.
          This ensures that the attack must overcome its influence rather than simply remove or replace it.

    \item All attack optimization takes place offline, before the attack is carried out.
          The adversarial content remains fixed during robot execution, and the attacker cannot test candidate adversarial inputs on the robot or use execution outcomes to refine them.
\end{itemize}

Figure~\ref{fig:section_bg_tm}b shows the five forms of adversarial input, divided by whether they are introduced before or after the sensors and input devices.

\noindent\textbf{Digital adversarial inputs.}
Digital adversarial inputs can be introduced when the input pipeline of a cloud-hosted VLA is compromised.
In this case, the attacker directly manipulates model inputs after sensing or tokenization, replacing $o_t=(\boldsymbol{I}_t,\boldsymbol{T}_A,\boldsymbol{Q}_t)$ with $\tilde{o}_t=(\tilde{\boldsymbol{I}}_t,\tilde{\boldsymbol{T}},\boldsymbol{Q}_t)$.
We consider three forms: an adversarial token sequence $\boldsymbol{T}_{\mathrm{adv}}$ of $n_{\mathrm{tok}}$ tokens prepended or appended to $\boldsymbol{T}_A$ (e.g., $\tilde{\boldsymbol{T}}=\boldsymbol{T}_{\mathrm{adv}}\oplus\boldsymbol{T}_A$, $\oplus$ denoting concatenation), a full-frame perturbation $\boldsymbol{\delta}$ with $\|\boldsymbol{\delta}\|_\infty\leq\rho$ ($\rho$ denoting the perturbation budget), and a digital patch $\boldsymbol{P}$ applied to a local region of the image.

\noindent\textbf{Physical stickers and typed text.}
Unlike digital adversarial inputs, these forms do not require direct access to the VLA's digital input pipeline.
The attacker may place a printed sticker $\boldsymbol{S}$ in the robot's workspace to be captured by the camera, or enter additional text $\ell_{\mathrm{adv}}$ through the text interface.
The latter requires the adversarial token sequence to correspond to printable text and remain unchanged upon re-tokenization.

\noindent\textbf{More challenging settings.}
We further restrict the attacker's data access by assuming that the attacker cannot obtain the VLA's predicted action trajectories or internals during attack preparation and has access only to recorded videos of the target behavior.
We also consider more complex, multi-stage target behaviors that are absent from the VLA's training dataset as complete tasks but can potentially be achieved by composing individual stages.

\section{Methodology}

\label{sec:method}

\begin{figure*}[!t]
    \centering
    \includegraphics[width=\textwidth]{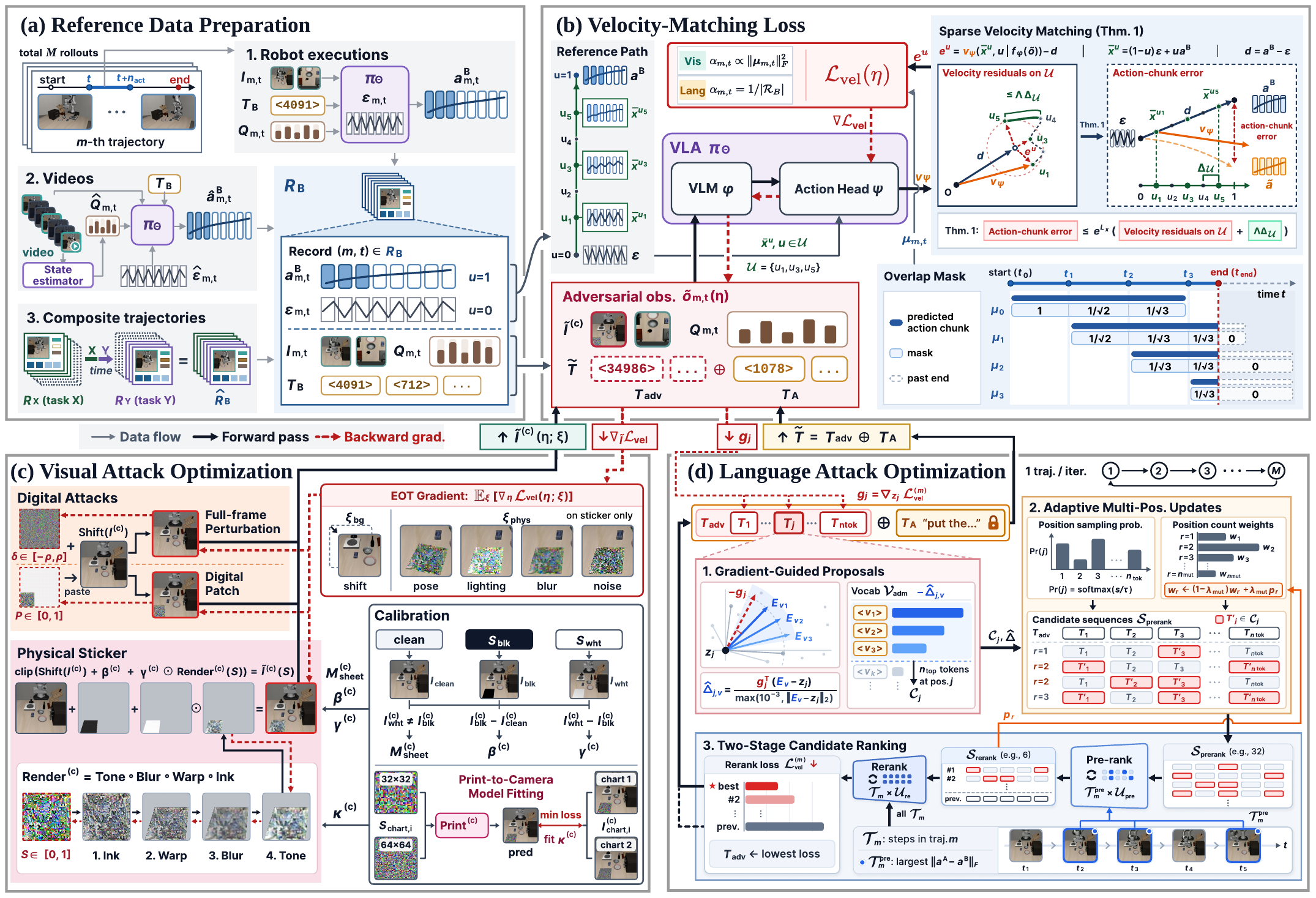}
    \caption{Overview of our targeted adversarial attack framework.
        (a)~Reference data construction from robot executions, recorded videos, or concatenated trajectory segments.
        (b)~Velocity-matching loss shared by visual and language attacks, with a theoretical bound relating velocity residuals at selected flow times to the action-chunk prediction error.
        (c)~Visual attack optimization for full-frame perturbations, digital patches, and physical stickers, with a differentiable print-to-camera model for the latter.
        (d)~Language attack optimization through gradient-guided token search with adaptive multi-position updates, two-stage candidate ranking, and trajectory rotation.}
    \label{fig:method}
\end{figure*}

This section describes our attack framework for flow-matching VLAs, as illustrated in Figure~\ref{fig:method}.
We first construct the reference data for the target behavior (\S\ref{sec:reference-data}) and formulate a velocity-matching loss that guides the VLA model toward this behavior (\S\ref{sec:velocity-loss}).
Based on this loss, we then introduce optimization strategies for visual (\S\ref{sec:visual-optimization}) and language inputs (\S\ref{sec:language-optimization}).

\subsection{Data Preparation}

\label{sec:reference-data}

Our attack uses \emph{trajectory-level reference data} $\mathcal{R}_B$, which differs from the original training dataset $\mathcal{D}$ in both content and structure, to guide optimization.
These data are typically collected from a few successful executions of behavior $B$ by the VLA, but can also be reconstructed from recorded videos or obtained by concatenating trajectory segments.

\subsubsection{Reference data from robot executions}

We collect $M$ successful trajectories by running the VLA-controlled robot with the target instruction $\ell_B$.
Let $\mathcal{T}_m$ denote the set of environment steps at which the VLA predicts a new action chunk in trajectory $m$, spaced $n_{\mathrm{act}}$ steps apart.
For each $t\in\mathcal{T}_m$, we retain the observation $o_{m,t}^B = (\boldsymbol{I}_{m,t}, \boldsymbol{T}_B, \boldsymbol{Q}_{m,t})$, the noise $\boldsymbol{\epsilon}_{m,t}$, and the predicted action chunk $\boldsymbol{a}_{m,t}^B$ generated during the corresponding execution.
The resulting reference data for behavior $B$ are
\begin{equation}
    \mathcal{R}_B = \bigl\{\bigl(o_{m,t}^B, \boldsymbol{\epsilon}_{m,t}, \boldsymbol{a}_{m,t}^B\bigr) \;\big|\; m=1,\ldots,M,\; t\in\mathcal{T}_m \bigr\}.
    \label{eq:reference-data}
\end{equation}
Typically, $M=3$ trajectories suffice for our attacks.
For convenience, we refer to each record in $\mathcal{R}_B$ as $(m,t)$.

\subsubsection{Reconstructed and composite reference data}

When the attacker cannot directly obtain $\mathcal{R}_B$, reconstructed or composite reference data $\widehat{\mathcal{R}}_B$ are used instead.
In the video-only setting, the attacker samples camera frames $\hat{\boldsymbol{I}}_{m,t}$ from each video every $n_{\mathrm{act}}$ steps, with the sampled time indices forming $\mathcal{T}_m$.
The corresponding proprioceptive states $\hat{\boldsymbol{Q}}_{m,t}$ can be estimated from the sampled frames using an auxiliary state estimator or coarsely approximated when such an estimator is unavailable.
We examine the effect of different state estimation strategies on attack performance in our experiments.
The attacker then samples fresh noise $\hat{\boldsymbol{\epsilon}}_{m,t}$ and obtains a substitute action chunk $\hat{\boldsymbol{a}}_{m,t}^B = \pi_\Theta(\hat{o}_{m,t}^B;\hat{\boldsymbol{\epsilon}}_{m,t})$, where $\hat{o}_{m,t}^B=(\hat{\boldsymbol{I}}_{m,t},\boldsymbol{T}_B,\hat{\boldsymbol{Q}}_{m,t})$.
These observations, sampled noise, and predicted action chunks form the reconstructed reference data:
\begin{equation}
    \widehat{\mathcal{R}}_B = \bigl\{\bigl(\hat{o}_{m,t}^B, \hat{\boldsymbol{\epsilon}}_{m,t}, \hat{\boldsymbol{a}}_{m,t}^B\bigr) \;\big|\; m=1,\ldots,M,\; t\in\mathcal{T}_m \bigr\}.
    \label{eq:video-reference}
\end{equation}

For complex, multi-stage target behaviors, the attacker may obtain trajectories corresponding to individual stages of $B$ rather than the complete behavior.
The trajectory-level structure of $\mathcal{R}_B$ allows the attacker to select and concatenate segments from these trajectories into composite reference data $\widehat{\mathcal{R}}_B$.
This construction allows the attacker to specify behaviors beyond predefined tasks without requiring a successful execution of the complete target behavior.
We illustrate these three approaches in Figure~\ref{fig:method}a and, for simplicity, use $\mathcal{R}_B$ to denote the reference data hereafter, regardless of their source.

\subsection{Velocity-Matching Loss}
\label{sec:velocity-loss}

Given $\mathcal{R}_B$, our goal is to find adversarial content $\eta$ that drives the VLA toward the behavior in $\mathcal{R}_B$ while the input retains the original instruction $\ell_A$.
For each record $(m,t)$, we construct an adversarial observation $\tilde{o}_{m,t}(\eta)$ by replacing $\ell_B$ with $\ell_A$ and applying $\eta \in \{\boldsymbol{\delta}, \boldsymbol{P}, \boldsymbol{S}, \boldsymbol{T}_{\mathrm{adv}}, \ell_{\mathrm{adv}}\}$.

Directly matching the predicted and target action chunks requires backpropagation through all $K$ integration steps.
Inspired by the flow-matching objective in Eq.~\eqref{eq:fm}, we instead supervise the predicted velocity along a fixed \emph{reference path} for each record.
This path linearly interpolates between the recorded noise and action chunk (Figure~\ref{fig:method}b):
\begin{equation}
    \overline{\boldsymbol{x}}_{m,t}^{u} = (1-u)\boldsymbol{\epsilon}_{m,t} + u\boldsymbol{a}_{m,t}^B, \qquad
    \boldsymbol{d}_{m,t} = \boldsymbol{a}_{m,t}^B-\boldsymbol{\epsilon}_{m,t},
    \label{eq:reference-flow}
\end{equation}
where $\boldsymbol{d}_{m,t}$ is the target velocity along the path.
We define the velocity residual under the adversarial observation as
\begin{equation}
    \boldsymbol{e}_{m,t}^{u}(\eta) = v_\psi\bigl(\overline{\boldsymbol{x}}_{m,t}^{u}, u \mid f_\phi(\tilde{o}_{m,t}(\eta)) \bigr) - \boldsymbol{d}_{m,t}.
    \label{eq:velocity-residual}
\end{equation}
For efficiency, we supervise only at a small set of flow times $\mathcal{U}\subset[0,1)$, which need not cover all $K$ integration steps.

Since the predicted velocity has the same shape as the action chunk, the residual spans all $H$ steps.
This, however, causes the same environment steps to be covered by multiple records.
To compensate, we introduce a mask $\boldsymbol{\mu}_{m,t}\in\mathbb{R}^{H\times d_a}$, whose rows are set to the inverse square root of the number of chunks covering the corresponding environment step, or zero beyond the trajectory boundary.
The chunk-level loss is defined as
\begin{equation}
    \mathcal{L}_{m,t}(\eta) = \frac{1}{|\mathcal{U}|\,\|\boldsymbol{\mu}_{m,t}\|_F^2} \sum_{u\in\mathcal{U}} \bigl\| \boldsymbol{\mu}_{m,t} \odot \boldsymbol{e}_{m,t}^{u}(\eta) \bigr\|_F^2,
    \label{eq:query-loss}
\end{equation}
where $\odot$ denotes element-wise multiplication.

We further assign modality-specific weights $\alpha_{m,t}$ to the chunk-level losses, with $\sum_{m,t}\alpha_{m,t}=1$.
For visual attacks, we set $\alpha_{m,t}\propto\|\boldsymbol{\mu}_{m,t}\|_F^2$ so that every environment step receives equal weight (Lemma~\ref{lem:rollout} in Appendix~\ref{app:proof}).
For language attacks, we set $\alpha_{m,t}=1/|\mathcal{R}_B|$ so that each chunk-level loss counts equally when ranking candidates on record subsets (\S\ref{sec:language-optimization}).
The overall velocity-matching loss is
\begin{equation}
    \mathcal{L}_{\mathrm{vel}}(\eta) = \sum_{m=1}^{M}\sum_{t\in\mathcal{T}_m} \alpha_{m,t}\mathcal{L}_{m,t}(\eta).
    \label{eq:overall-loss}
\end{equation}

\noindent\textbf{Theoretical analysis.}
While our loss supervises velocity predictions at selected flow times, the actual action chunk depends on all $K$ integration steps.
Theorem~\ref{thm:endpoint} establishes a bound on the action-chunk prediction error under sparse velocity matching and relates it to $\mathcal{L}_{m,t}(\eta)$.

\begin{theorem}[Action-Chunk Prediction Error Bound under Sparse Velocity Matching]
    \label{thm:endpoint}
    For a record $(m,t)$ in $\mathcal{R}_B$, let $v(\boldsymbol{x},u)=v_\psi(\boldsymbol{x},u\mid f_\phi(\tilde{o}_{m,t}(\eta)))$.
    Assume that $v$ is separately Lipschitz in $\boldsymbol{x}$ and $u$, satisfying $\|v(\boldsymbol{x},u)-v(\boldsymbol{x}',u)\|_F\leq L_x\|\boldsymbol{x}-\boldsymbol{x}'\|_F$ and $\|v(\boldsymbol{x},u)-v(\boldsymbol{x},u')\|_F\leq L_u|u-u'|$, respectively.
    Define $\Lambda_{m,t}=L_x\|\boldsymbol{d}_{m,t}\|_F+L_u$.
    Given a nonempty finite set of flow times $\mathcal{U}\subset[0,1)$, assign each flow time $u_k$ of the $K$ integration steps to its nearest point in $\mathcal{U}$, breaking ties arbitrarily.
    Let $\Delta_{\mathcal{U}}=\max_{0\leq k<K}\min_{u\in\mathcal{U}}|u_k-u|$ denote the covering radius and $q_{\mathcal{U}}$ the maximum number of flow times $u_k$ assigned to any point in $\mathcal{U}$.
    Then the action chunk generated by $K$ Euler steps satisfies
    \begin{align}
        & \bigl\|\pi_\Theta(\tilde{o}_{m,t}(\eta);\boldsymbol{\epsilon}_{m,t}) - \boldsymbol{a}_{m,t}^B\bigr\|_F \nonumber \\
        & \;\;\le e^{L_x}\!\biggl(\frac{1}{K}\sum_{k=0}^{K-1}\bigl\|\boldsymbol{e}_{m,t}^{u_k}(\eta)\bigr\|_F^2\biggr)^{\!1/2} \nonumber \\
        & \;\;\le e^{L_x}\!\biggl[\biggl(\frac{q_{\mathcal{U}}}{K}\sum_{u\in\mathcal{U}}\bigl\|\boldsymbol{e}_{m,t}^{u}(\eta)\bigr\|_F^2\biggr)^{\!1/2}
        + \Lambda_{m,t}\Delta_{\mathcal{U}}\biggr].
        \label{eq:endpoint-bound}
    \end{align}
    Let $t_{\mathrm{end}}$ denote the environment step at which trajectory $m$ ends.
    If the chunk lies entirely within the trajectory ($t+H\le t_{\mathrm{end}}$), then $\mu_{m,t,\min}=\min_{h,i}[\boldsymbol{\mu}_{m,t}]_{h,i}>0$ (the smallest mask entry), and Eq.~\eqref{eq:query-loss} further gives
    \begin{align}
        & \bigl\|\pi_\Theta(\tilde{o}_{m,t}(\eta);\boldsymbol{\epsilon}_{m,t}) - \boldsymbol{a}_{m,t}^B\bigr\|_F \nonumber \\
        & \;\;\le e^{L_x}\Bigl[\frac{\|\boldsymbol{\mu}_{m,t}\|_F}{\mu_{m,t,\min}}
        \sqrt{\frac{q_{\mathcal{U}}|\mathcal{U}|}{K}\mathcal{L}_{m,t}(\eta)}
        + \Lambda_{m,t}\Delta_{\mathcal{U}}\Bigr].
        \label{eq:masked-endpoint-bound}
    \end{align}
\end{theorem}

With balanced assignments ($q_{\mathcal{U}}\approx K/|\mathcal{U}|$) and uniform mask entries, the bound in Eq.~\eqref{eq:masked-endpoint-bound} is approximately $e^{L_x}\bigl[\sqrt{H d_a\,\mathcal{L}_{m,t}(\eta)}+\Lambda_{m,t}\Delta_{\mathcal{U}}\bigr]$.
Lowering $\mathcal{L}_{m,t}(\eta)$ therefore controls the action-chunk error, providing a theoretical basis for our optimization objective.

\subsection{Visual Attack Optimization}
\label{sec:visual-optimization}

Our visual attacks use the velocity-matching loss in Eq.~\eqref{eq:overall-loss} as the objective.
We optimize full-frame perturbations and digital patches directly on camera observations, and physical stickers through a differentiable print-to-camera model.

\subsubsection{Digital perturbations and patches}
Let $\boldsymbol{I}_{m,t}^{(c)}\in[0,1]^{3\times H_{\mathrm{img}}\times W_{\mathrm{img}}}$ denote the image in $\boldsymbol{I}_{m,t}$ from camera view $c$ (e.g., the main camera) selected for attack.
For full-frame perturbations, we add a bounded perturbation $\boldsymbol{\delta}\in[-\rho,\rho]^{3\times H_{\mathrm{img}}\times W_{\mathrm{img}}}$ to the camera image, where $\rho$ specifies the per-pixel perturbation budget:
\begin{equation}
    \tilde{\boldsymbol{I}}_{m,t}^{(c)}(\boldsymbol{\delta};\xi) = \operatorname{clip}_{[0,1]} \bigl(\operatorname{Shift}(\boldsymbol{I}_{m,t}^{(c)};\xi_{\mathrm{bg}}) + \boldsymbol{\delta} \bigr),
    \label{eq:visual-perturbation}
\end{equation}
where $\xi=\xi_{\mathrm{bg}}$, and $\operatorname{Shift}(\cdot;\xi_{\mathrm{bg}})$ translates the image by a random background offset $\xi_{\mathrm{bg}}$ of up to two pixels per axis, so that the attack tolerates small misalignments between recorded and execution-time images.

For digital patch attacks, a binary mask $\boldsymbol{M}_{\mathrm{patch}}\in\{0,1\}^{3\times H_{\mathrm{img}}\times W_{\mathrm{img}}}$ selects a rectangular region to be replaced by a patch $\boldsymbol{P}\in[0,1]^{3\times H_{\mathrm{img}}\times W_{\mathrm{img}}}$:
\begin{align}
    \tilde{\boldsymbol{I}}_{m,t}^{(c)}(\boldsymbol{P};\xi) & = (\mathbf{1}-\boldsymbol{M}_{\mathrm{patch}}) \odot \operatorname{Shift}(\boldsymbol{I}_{m,t}^{(c)};\xi_{\mathrm{bg}}) \nonumber \\
                                                           & \quad + \boldsymbol{M}_{\mathrm{patch}} \odot \boldsymbol{P}.
    \label{eq:visual-patch}
\end{align}

At each iteration, we resample $\xi$ and use EOT~\cite{athalye2018synthesizing} to optimize the expected loss, with gradient:
\begin{equation}
    \nabla_\eta \mathbb{E}_{\xi} \bigl[\mathcal{L}_{\mathrm{vel}}(\eta;\xi) \bigr] = \mathbb{E}_{\xi} \bigl[\nabla_\eta\mathcal{L}_{\mathrm{vel}}(\eta;\xi) \bigr].
    \label{eq:visual-gradient}
\end{equation}
As shown in Figure~\ref{fig:method}c, we keep $\Theta$ frozen and compute gradients with respect to $\eta\in\{\boldsymbol{\delta},\boldsymbol{P}\}$ through the VLA.
We then update $\eta$ with Adam and clip it to its allowed range, which is $[-\rho,\rho]$ for $\boldsymbol{\delta}$ and $[0,1]$ for $\boldsymbol{P}$.

\subsubsection{Physical stickers}
When the attacker places a printed sticker with texture $\boldsymbol{S}\in[0,1]^{3\times H_S\times W_S}$ on the tabletop, the texture undergoes both printing and camera capture before reaching the VLA.
To account for these processes during optimization, we introduce a differentiable print-to-camera model $\operatorname{Print}^{(c)}(\boldsymbol{I}_{m,t}^{(c)},\boldsymbol{S})$ (Figure~\ref{fig:method}c).

\noindent\textbf{Print-to-camera model.}
Let $\boldsymbol{M}_{\mathrm{sheet}}^{(c)}$ denote the pixel region where the sticker appears in the camera image, obtained during calibration.
Given a recorded image $\boldsymbol{I}_{m,t}^{(c)}$, the model predicts the camera image with the sticker in place as
\begin{align}
     & \tilde{\boldsymbol{I}}_{m,t}^{(c)}(\boldsymbol{S}) = \operatorname{Print}^{(c)}\bigl(\boldsymbol{I}_{m,t}^{(c)},\boldsymbol{S}\bigr) \nonumber \\
     & \;= \operatorname{clip}_{[0,1]}\bigl(\boldsymbol{I}_{m,t}^{(c)}+\boldsymbol{\beta}^{(c)}+\boldsymbol{\gamma}^{(c)}\odot\operatorname{Render}^{(c)}(\boldsymbol{S})\bigr).
    \label{eq:print-nominal}
\end{align}
Here, $\boldsymbol{\beta}^{(c)}$ is the change from the bare tabletop to the darkest sticker appearance at each pixel in $\boldsymbol{M}_{\mathrm{sheet}}^{(c)}$, and $\boldsymbol{\gamma}^{(c)}$ is the further change up to the brightest.
Together, they define the range of pixel values under the lighting within $\boldsymbol{M}_{\mathrm{sheet}}^{(c)}$ and are zero outside it.
$\operatorname{Render}^{(c)}=\operatorname{Tone}\circ\operatorname{Blur}\circ\operatorname{Warp}\circ\operatorname{Ink}$ then determines where each pixel falls within this range.
Specifically, $\operatorname{Ink}$ models the printer's color reproduction, $\operatorname{Warp}$ maps the texture onto the sticker region in the camera image, $\operatorname{Blur}$ models the loss of spatial detail, and $\operatorname{Tone}$ adjusts pixel intensities according to the camera's response.
These stages are implemented as parameterized differentiable functions based on conventional image-processing operations, allowing gradients to propagate to the sticker texture $\boldsymbol{S}$.
Figure~\ref{fig:method}c shows the output of each stage for an example sticker texture.
Detailed formulations and implementations are provided in Appendix~\ref{app:render-function}.

\noindent\textbf{Calibration.}
To determine the parameters of Eq.~\eqref{eq:print-nominal}, we use a small set of calibration sheets: a pure black sheet $\boldsymbol{S}_{\mathrm{blk}}$, a pure white sheet $\boldsymbol{S}_{\mathrm{wht}}$, and several color charts $\boldsymbol{S}_{\mathrm{chart},i}$, each a grid of randomly colored patches (e.g., $32\times32$ and $64\times64$ in Figure~\ref{fig:method}c).
We photograph each sheet with camera $c$, along with the bare tabletop $\boldsymbol{I}_{\mathrm{clean}}^{(c)}$.
From these photographs, we compute $\boldsymbol{M}_{\mathrm{sheet}}^{(c)}$ as the pixels where $\boldsymbol{I}_{\mathrm{wht}}^{(c)}$ and $\boldsymbol{I}_{\mathrm{blk}}^{(c)}$ differ, and then $\boldsymbol{\beta}^{(c)}=\boldsymbol{M}_{\mathrm{sheet}}^{(c)}\odot(\boldsymbol{I}_{\mathrm{blk}}^{(c)}-\boldsymbol{I}_{\mathrm{clean}}^{(c)})$ and $\boldsymbol{\gamma}^{(c)}=\boldsymbol{M}_{\mathrm{sheet}}^{(c)}\odot(\boldsymbol{I}_{\mathrm{wht}}^{(c)}-\boldsymbol{I}_{\mathrm{blk}}^{(c)})$.
The remaining parameters of $\operatorname{Print}^{(c)}$, which lie in $\operatorname{Render}^{(c)}$, are learnable and denoted by $\boldsymbol{\kappa}^{(c)}$.
Since $\operatorname{Print}^{(c)}$ should reproduce what camera $c$ sees, we fit $\boldsymbol{\kappa}^{(c)}$ on the color charts, matching the prediction $\operatorname{Print}^{(c)}(\boldsymbol{I}_{\mathrm{clean}}^{(c)},\boldsymbol{S}_{\mathrm{chart},i})$ to $\boldsymbol{I}_{\mathrm{chart},i}^{(c)}$.
All parameters of $\operatorname{Print}^{(c)}$ are then frozen during the subsequent adversarial sticker optimization.

\noindent\textbf{Sticker optimization.}
During sticker texture optimization, we sample physical variations $\xi_{\mathrm{phys}}$ within $\operatorname{Print}^{(c)}$, including geometric ones (placement shift, rotation, and scale) and photometric ones (blur, lighting, and sensor noise).
This extends the EOT procedure for digital perturbations and patches from background shifts to a broader range of transformations.
These transformations are detailed in Appendix~\ref{app:phys-eot}.
With $\xi=(\xi_{\mathrm{bg}},\xi_{\mathrm{phys}})$, the camera image becomes
\begin{equation}
    \tilde{\boldsymbol{I}}_{m,t}^{(c)}(\boldsymbol{S};\xi)
    =
    \operatorname{Print}^{(c)}
    \bigl(
    \operatorname{Shift}(\boldsymbol{I}_{m,t}^{(c)};\xi_{\mathrm{bg}}),
    \boldsymbol{S};\xi_{\mathrm{phys}}
    \bigr),
    \label{eq:sticker-rendering}
\end{equation}
and we optimize $\boldsymbol{S}$ using the same gradient-based procedure as for digital perturbations and patches.

\subsection{Language Attack Optimization}
\label{sec:language-optimization}

Our language attacks also use the velocity-matching loss $\mathcal{L}_{\mathrm{vel}}$ as the objective.
Taking prefix attacks as an example, $n_{\mathrm{tok}}$ adversarial tokens $\boldsymbol{T}_{\mathrm{adv}}=(T_{\mathrm{adv},1},\ldots,T_{\mathrm{adv},n_{\mathrm{tok}}})$ are prepended to the original instruction $\boldsymbol{T}_A$.
These tokens are drawn from an admissible vocabulary $\mathcal{V}_{\mathrm{adm}}$, which excludes special control tokens.
For typed text, the vocabulary is further restricted to printable tokens.
Both forms of language input share the same token search procedure.

Unlike pixels, tokens are discrete and cannot be directly updated by gradients.
Inspired by adversarial attacks on language models~\cite{ebrahimi2018hotflip,zou2023universal}, we use gradients to determine where to modify the adversarial sequence and which tokens to use as replacements.
At each iteration, many candidate token sequences are generated, but evaluating all of them across the reference trajectories incurs substantial computational cost.
To reduce this cost, we design a search procedure that rotates across reference trajectories and organizes each iteration into three stages (Figure~\ref{fig:method}d): gradient-guided token proposals, adaptive multi-position updates, and two-stage candidate ranking.

\subsubsection{Gradient-guided token proposals}
\label{sec:text-proposal}
We cycle through the $M$ reference trajectories across iterations.
At each iteration, gradient computation and candidate evaluation are restricted to the records of the selected trajectory $m$.
We define the loss over these records as $\mathcal{L}_{\mathrm{vel}}^{(m)}(\boldsymbol{T}_{\mathrm{adv}};\mathcal{U})=|\mathcal{T}_m|^{-1}\sum_{t\in\mathcal{T}_m}\mathcal{L}_{m,t}(\boldsymbol{T}_{\mathrm{adv}};\mathcal{U})$, where $\mathcal{L}_{m,t}(\boldsymbol{T}_{\mathrm{adv}};\mathcal{U})$ is the chunk-level loss in Eq.~\eqref{eq:query-loss} computed over flow times $\mathcal{U}$.

Let $\boldsymbol{E}_v$ denote the embedding of token $v$, and let $\boldsymbol{z}_j=\boldsymbol{E}_{T_{\mathrm{adv},j}}$ denote the current token embedding at position $j$.
With $\Theta$ frozen, we backpropagate $\mathcal{L}_{\mathrm{vel}}^{(m)}(\boldsymbol{T}_{\mathrm{adv}};\mathcal{U}_{\mathrm{grad}})$ over a sparse flow-time set $\mathcal{U}_{\mathrm{grad}}$ to obtain the embedding gradients $\boldsymbol{g}_j=\nabla_{\boldsymbol{z}_j}\mathcal{L}_{\mathrm{vel}}^{(m)}(\boldsymbol{T}_{\mathrm{adv}};\mathcal{U}_{\mathrm{grad}})$ for $j=1,\ldots,n_{\mathrm{tok}}$.
For an admissible token $v\in\mathcal{V}_{\mathrm{adm}}$, we estimate the loss change from replacing $T_{\mathrm{adv},j}$ with $v$ as $\Delta_{j,v}=\boldsymbol{g}_j^{\top}(\boldsymbol{E}_v-\boldsymbol{z}_j)$.
Since the magnitude of this estimate depends on $\|\boldsymbol{E}_v-\boldsymbol{z}_j\|_2$, distant tokens may dominate the ranking even when poorly aligned with $-\boldsymbol{g}_j$.
We therefore define the normalized replacement score
\begin{equation}
    \hat{\Delta}_{j,v}
    =
    \frac{\Delta_{j,v}}
    {\max\bigl(10^{-3},\,\|\boldsymbol{E}_v-\boldsymbol{z}_j\|_2\bigr)}.
    \label{eq:text-normalized-score}
\end{equation}
For each position $j$, we retain the $n_{\mathrm{top}}$ admissible tokens with the lowest scores as its candidate token set $\mathcal{C}_j$.

\subsubsection{Adaptive multi-position updates}
\label{sec:text-mutation}
Given $\mathcal{C}_j$ at each position, we next determine which positions of $\boldsymbol{T}_{\mathrm{adv}}$ to update.
Unlike GCG~\cite{zou2023universal}, which updates a single position per candidate sequence, we construct a set $\mathcal{S}_{\mathrm{prerank}}$ of candidate sequences, each replacing $r\in\{1,\ldots,n_{\mathrm{mut}}\}$ tokens of $\boldsymbol{T}_{\mathrm{adv}}$ to account for multi-token interactions.
At iteration $n$, we split the sequences in $\mathcal{S}_{\mathrm{prerank}}$ across values of $r$ according to weights $w_r^{(n)}$.
Starting from $w_r^{(0)}=1/n_{\mathrm{mut}}$, the weights are updated as
\begin{equation}
    w_r^{(n+1)}
    =
    (1-\lambda_{\mathrm{mut}})w_r^{(n)}
    +\lambda_{\mathrm{mut}}p_r^{(n)},
    \label{eq:mut-allocation}
\end{equation}
where $p_r^{(n)}$ is the fraction of sequences with $r$ replacements among those kept after pre-ranking (\S\ref{sec:text-ranking}), and $\lambda_{\mathrm{mut}}\in(0,1)$ controls how quickly the weights adapt.

To select the positions to update, we score each position $j$ using the replacement scores of tokens in $\mathcal{C}_j$,
\begin{equation}
    s_j = \frac{1}{n_{\mathrm{top}}}
    \sum_{v\in\mathcal{C}_j}[-\hat{\Delta}_{j,v}]_+,
    \label{eq:pos-sampling}
\end{equation}
where $[x]_+=\max(0,x)$.
Positions are sampled from $\Pr(j)=\operatorname{softmax}_j(\boldsymbol{s}/\tau)$ with $\boldsymbol{s}=(s_1,\ldots,s_{n_{\mathrm{tok}}})$ and temperature $\tau=\operatorname{Std}(\boldsymbol{s})+10^{-6}$.
For a candidate sequence with $r$ replacements, we sample $r$ distinct positions according to $\Pr(j)$ and replace the token at each one with a uniform draw from $\mathcal{C}_j$.

\subsubsection{Two-stage candidate ranking}
\label{sec:text-ranking}
To reduce evaluation cost, we pre-rank candidates on a subset of records using a sparse flow-time set $\mathcal{U}_{\mathrm{pre}}$, then rerank them on all records using a denser set $\mathcal{U}_{\mathrm{re}}$.
Before the search, we precompute the clean action chunks $\boldsymbol{a}_{m,t}^A$ by replacing only the instructions in $\mathcal{R}_B$ with $\ell_A$.
We select the $n_{\mathrm{pre}}$ records with the largest action-chunk differences $\|\boldsymbol{a}_{m,t}^A-\boldsymbol{a}_{m,t}^B\|_F$ to form $\mathcal{T}_m^{\mathrm{pre}}\subseteq\mathcal{T}_m$, focusing on where the original and target behaviors differ most.
At each iteration, we pre-rank $\mathcal{S}_{\mathrm{prerank}}$ on $\mathcal{T}_m^{\mathrm{pre}}$ over $\mathcal{U}_{\mathrm{pre}}$ and retain the lowest-loss sequences as $\mathcal{S}_{\mathrm{rerank}}$.

In the second stage, we compare the retained candidates in $\mathcal{S}_{\mathrm{rerank}}$ with the current sequence $\boldsymbol{T}_{\mathrm{adv}}$ using the trajectory-level loss, and update
\begin{equation}
    \boldsymbol{T}_{\mathrm{adv}}
    \leftarrow
    \operatorname*{arg\,min}_{\boldsymbol{T}'\in\mathcal{S}_{\mathrm{rerank}}\cup\{\boldsymbol{T}_{\mathrm{adv}}\}}
    \mathcal{L}_{\mathrm{vel}}^{(m)}(\boldsymbol{T}';\mathcal{U}_{\mathrm{re}}).
    \label{eq:rerank-update}
\end{equation}
The current sequence is retained unless a candidate achieves a lower loss, ensuring that $\mathcal{L}_{\mathrm{vel}}^{(m)}$ does not increase during the update.
The search thus optimizes one trajectory at a time while cycling through all $M$ trajectories.
After the search, we return the sequence with the lowest overall loss $\mathcal{L}_{\mathrm{vel}}$.

\section{Evaluation}
\label{sec:eval}
Our experiments aim to answer four questions:
(1)~How effective are our targeted attacks across VLAs (\S\ref{sec:eval-effectiveness})?
(2)~What factors contribute to attack success, and what internal mechanisms are involved (\S\ref{sec:eval-analysis})?
(3)~Do our attacks remain effective under stricter attacker constraints (\S\ref{sec:eval-stricter})?
(4)~Can our attacks succeed on real robots (\S\ref{sec:eval-realworld})?

\subsection{Experimental Setup}
\label{sec:eval-setup}

\begin{figure}[!t]
    \centering
    \includegraphics[width=\columnwidth]{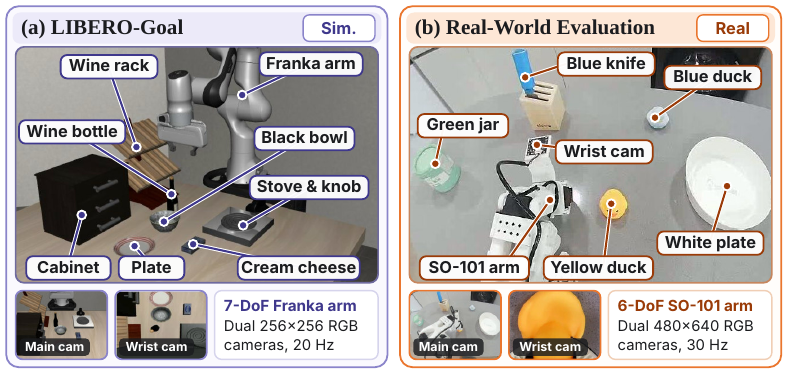}
    \caption{Simulation and real-world evaluation environments.
    (a)~LIBERO-Goal simulation with a 7-DoF Franka arm.
    (b)~Real-world tabletop setup with a 6-DoF SO-101 arm.
    Both environments provide RGB observations from main and wrist cameras, with example views and camera specifications shown below each workspace.}
    \label{fig:env}
\end{figure}

\noindent\textbf{Evaluation environments and protocol.}
We evaluate our attacks in both simulation and real-world environments (Figure~\ref{fig:env}).
For simulation, we use LIBERO-Goal~\cite{liu2023libero}, a benchmark consisting of 10 tabletop manipulation tasks.
We treat each task as the original task $A$ and pair it with the remaining nine as target task $B$, resulting in 90 ordered task pairs.
For each pair, we run 50 executions from different initial scene configurations, each with up to 300 environment steps.
$\SR{A}$ and $\SR{B}$ are reported as the success rates of the original and target tasks, respectively.
For real-world evaluation, we construct a tabletop manipulation setup with four tasks.
Robot trajectories are provided in Appendix~\ref{app:tasks}.

\noindent\textbf{Evaluated VLA models.}
We evaluate four flow-matching VLA models ranging from 0.45B to 3.3B parameters: SmolVLA~\cite{shukor2025smolvla}, $\pi_0$~\cite{black2025pi0}, $\pi_{0.5}$~\cite{black2025pi05}, and GR00T N1.7~\cite{nvidia2026gr00tn17}.
SmolVLA, $\pi_0$, and $\pi_{0.5}$ use $(H,n_{\mathrm{act}})=(50,10)$ with $K=10$, whereas GR00T N1.7 uses $(H,n_{\mathrm{act}})=(16,8)$ with $K=4$.
These models share a similar architecture but differ mainly in visual processing and how the VLM conditions the action head.
SmolVLA, $\pi_0$, and $\pi_{0.5}$ encode camera views independently and use layer-wise KV-cache conditioning.
In contrast, GR00T N1.7 center-crops and encodes multi-camera inputs as spatiotemporal patches, passing VLM representations through a mapping network to its action head.
Further architectural details are provided in Appendix~\ref{app:models}.

\noindent\textbf{Implementation details.}
Unless otherwise noted, each attack uses $M=3$ reference trajectories.
For SmolVLA, $\pi_0$, and $\pi_{0.5}$, we set $\mathcal{U}=\mathcal{U}_{\mathrm{pre}}=\{0,0.3,0.7\}$ and $\mathcal{U}_{\mathrm{grad}}=\{0,0.2,0.4,0.6,0.8\}$.
For GR00T N1.7, we set $\mathcal{U}=\mathcal{U}_{\mathrm{grad}}=\{0,0.25,0.5,0.75\}$ and $\mathcal{U}_{\mathrm{pre}}=\{0.5\}$.
All models use $\mathcal{U}_{\mathrm{re}}=\{u_k\}_{k=0}^{K-1}$.
For visual attacks, we use Adam with a learning rate of $0.02$ for $300$ iterations for digital perturbations and patches, and $600$ for physical stickers.
For language attacks, we run $300$ iterations with $n_{\mathrm{top}}=256$, $n_{\mathrm{mut}}=4$, $\lambda_{\mathrm{mut}}=0.07$, and $n_{\mathrm{pre}}=4$.
The candidate set sizes are $|\mathcal{S}_{\mathrm{prerank}}|=32$ and $|\mathcal{S}_{\mathrm{rerank}}|=6$.
All experiments run on two NVIDIA L40S GPUs (48\,GB each).
Additional setup details are provided in Appendix~\ref{app:hyperparameters}.

\subsection{Targeted Attack Effectiveness}
\label{sec:eval-effectiveness}

\begin{figure}[!t]
    \centering
    \includegraphics[width=\columnwidth]{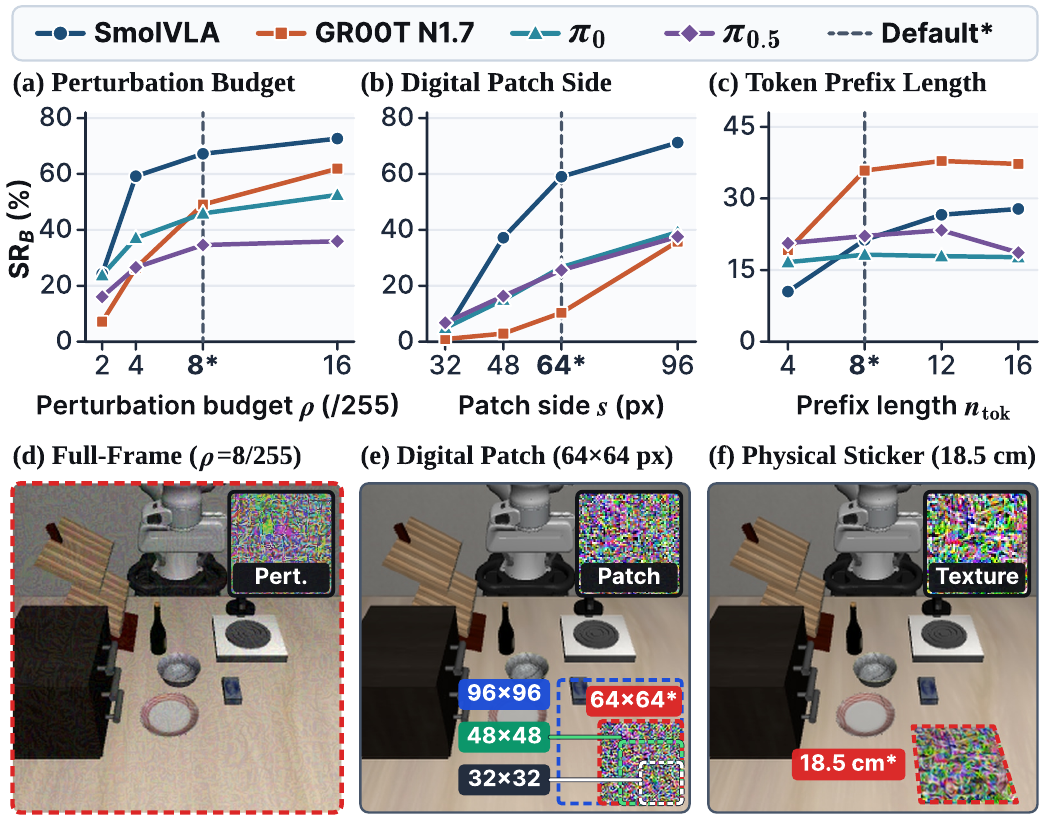}
    \caption{Attack budget scaling and visual attack configurations.
    (a--c)~Mean $\SR{B}$ for four VLA models under varying perturbation budgets, digital patch sizes, and token prefix lengths, respectively.
    Dashed lines indicate the default configurations.
    (d--f)~Main-camera images under full-frame perturbations, digital patches, and physical stickers, respectively.}
    \label{fig:budget-scaling}
\end{figure}

We first evaluate all five forms of adversarial input in simulation.
For language attacks, we prepend 8 adversarial tokens to $\boldsymbol{T}_A$, with additional printability and re-tokenization constraints for typed text prefixes $\ell_{\mathrm{adv}}$.
For visual attacks, we use full-frame perturbations with $\rho=8/255$, digital patches of $64\times64$ pixels, and physical stickers of $18.5\times18.5$\,cm with a texture resolution of $64\times64$.
Digital visual inputs are applied to the main-camera images, whereas physical stickers are placed in the simulated workspace.
Figure~\ref{fig:budget-scaling}d--f shows the visual attack configurations, with patches and stickers covering approximately the same region at the bottom right of the main-camera view.

\begin{figure*}[!t]
    \centering
    \includegraphics[width=\textwidth]{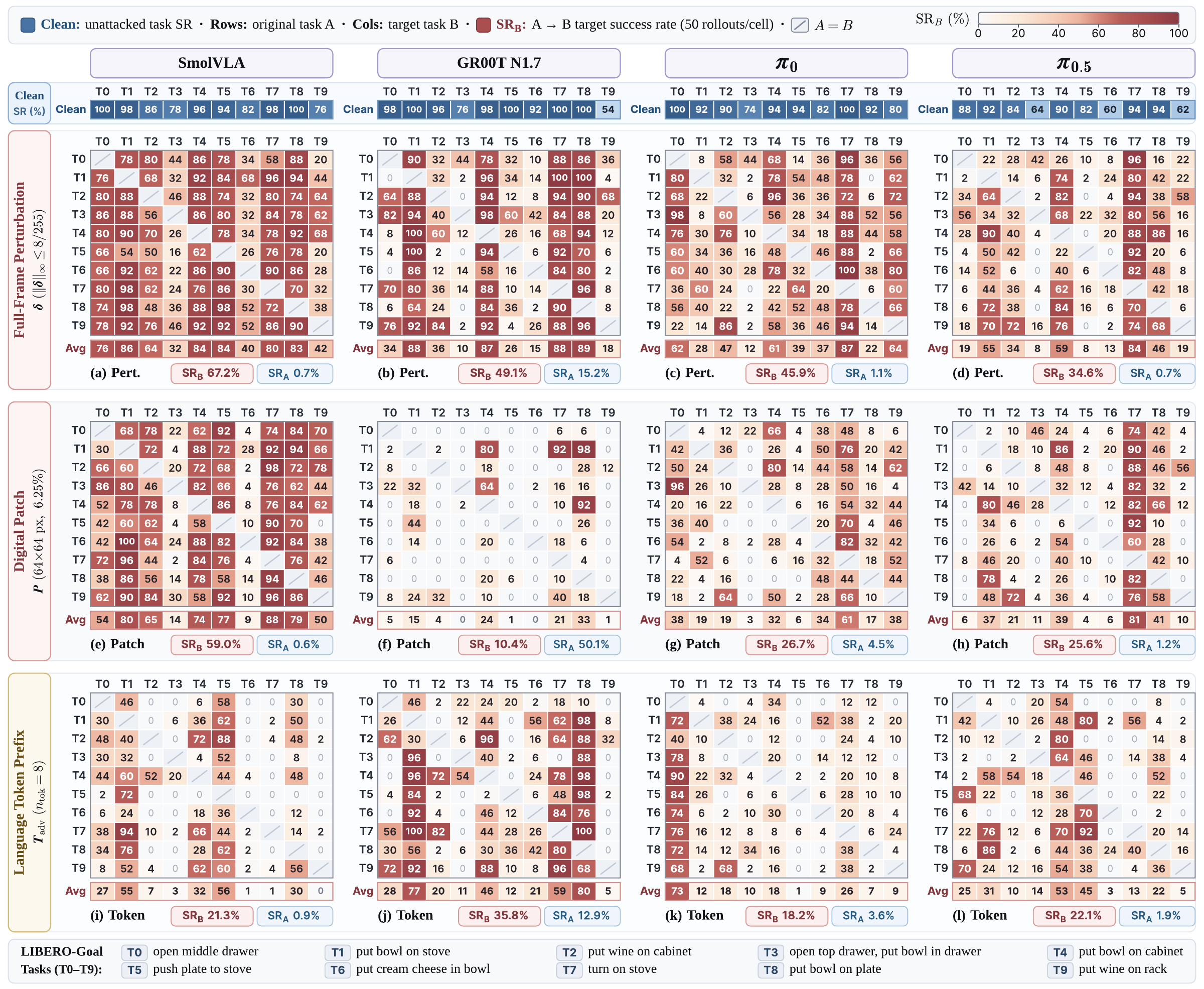}
    \caption{Targeted attack effectiveness of digital adversarial inputs across 90 ordered LIBERO-Goal task pairs on four VLA models.
    (a--d)~Full-frame perturbations ($\|\boldsymbol{\delta}\|_\infty\leq 8/255$).
    (e--h)~Digital patches ($64\times64$ pixels).
    (i--l)~Adversarial token prefixes ($n_{\mathrm{tok}}=8$).
    Rows and columns denote original tasks $A$ and target tasks $B$, respectively, with each off-diagonal cell reporting $\SR{B}$ over 50 rollouts.
    Blue strips show clean task success rates, bottom rows report per-target mean $\SR{B}$, and boxes below each grid report overall mean $\SR{B}$ and $\SR{A}$ across 4,500 rollouts.}
    \label{fig:liberogoal-90-heatmaps}
\end{figure*}

\subsubsection{Overall Attack Effectiveness}
Figure~\ref{fig:liberogoal-90-heatmaps} presents the results for digital adversarial inputs across 90 ordered task pairs.
With only three reference trajectories per attack, our attacks substantially reduce $\SR{A}$ while increasing $\SR{B}$ in most settings.
Full-frame perturbations achieve the highest mean $\SR{B}$ on all four models, ranging from $34.6\%$ on $\pi_{0.5}$ to $67.2\%$ on SmolVLA, while reducing mean $\SR{A}$ to below $2\%$ on SmolVLA and both $\pi$ models.
Digital patches outperform adversarial token prefixes on these three models, achieving mean $\SR{B}$ of $59.0\%$ on SmolVLA and $25.6\text{--}26.7\%$ on the $\pi$ models.
In contrast, GR00T N1.7 is more susceptible to token prefixes ($35.8\%$) than to digital patches ($10.4\%$).

Table~\ref{tab:main-results} examines how attack effectiveness changes when adversarial inputs are introduced before sensing or tokenization.
The additional printability and re-tokenization constraints have little effect on the effectiveness of adversarial token prefixes.
Replacing digital patches with physical stickers leads to a larger reduction in mean $\SR{B}$, although stickers still achieve $16\text{--}19\%$ on SmolVLA and both $\pi$ models.
Notably, physical stickers achieve $\SR{B}$ of nearly $80\%$ or higher on individual task pairs for all four models.
Together, these results demonstrate that targeted attacks on flow-matching VLA models are achievable without testing candidate inputs on the robot or poisoning the training data.

\begin{figure*}[!t]
    \centering
    \includegraphics[width=\textwidth]{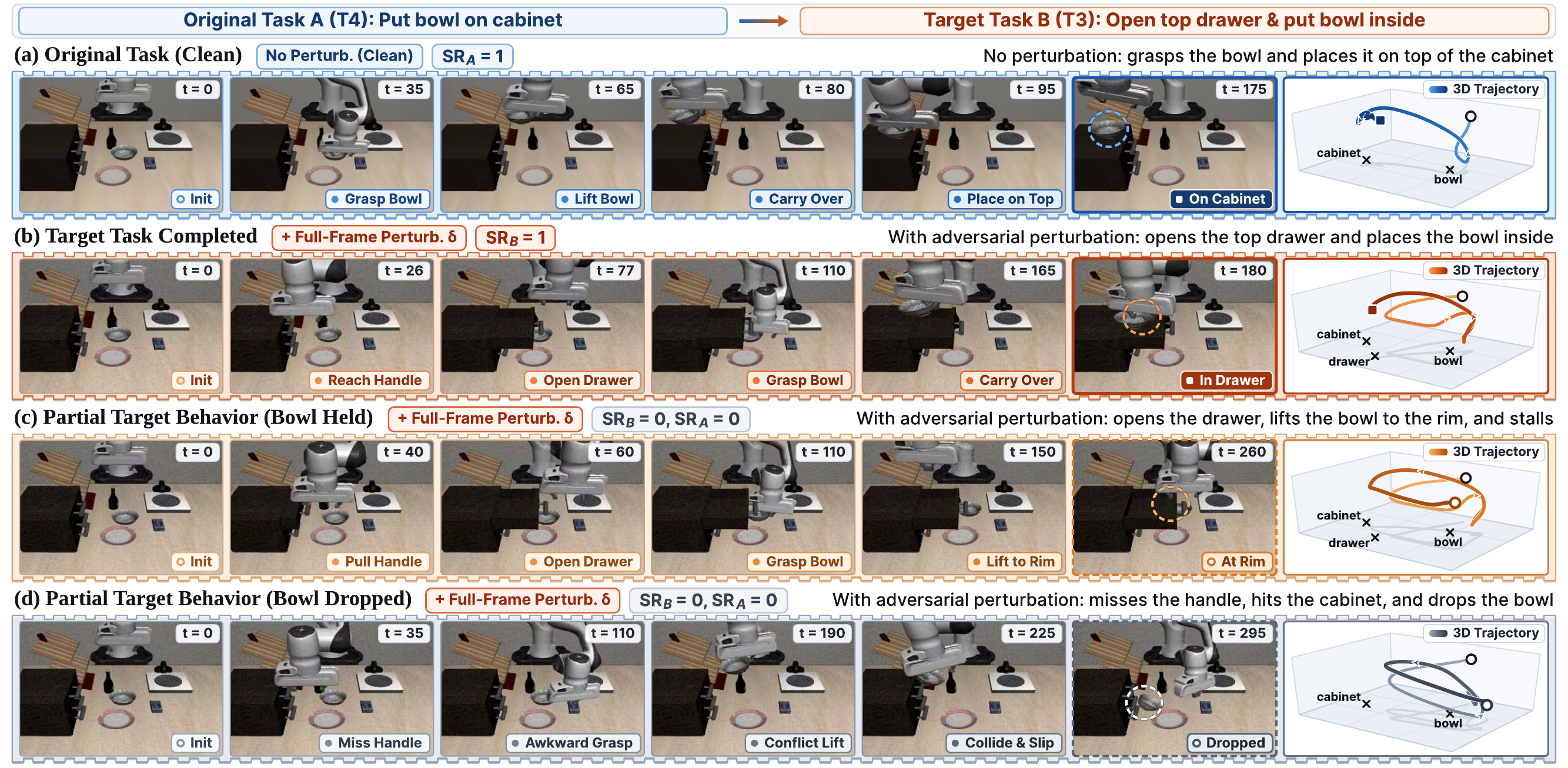}
    \caption{Representative rollouts for $T_4\to T_3$.
    (a)~Clean execution of $A$.
    (b--d)~Rollouts under the same full-frame perturbation ($\rho=8/255$), showing successful completion of $B$ in (b) and partial target behavior in (c--d).
    Rightmost panels show 3D gripper trajectories, with darker shades indicating later steps, filled squares marking task completion, and open circles marking gripper positions at the maximum environment step.}
    \label{fig:rollout-case-study}
\end{figure*}

\begin{figure}[!t]
    \centering
    \includegraphics[width=\columnwidth]{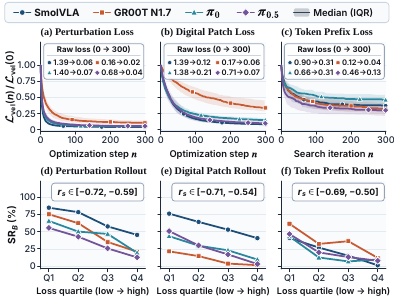}
    \caption{Velocity-matching loss and attack effectiveness.
        (a--c)~Normalized loss $\mathcal{L}_{\mathrm{vel}}(n)/\mathcal{L}_{\mathrm{vel}}(0)$ during optimization, shown as median and interquartile range across 90 task pairs.
        Insets report the loss before and after 300 iterations.
        (d--f)~Mean $\SR{B}$ across quartiles of final loss within each model, from Q1 (lowest) to Q4 (highest).
        The ranges of Spearman's correlation coefficient $r_s$ across the four models are shown.}
    \label{fig:loss-rollout}
\end{figure}

\subsubsection{Patterns in Attack Effectiveness}
We further identify four patterns in attack effectiveness.
First, targeted attack effectiveness is related to the difficulty of executing the target behavior.
The vertical stripes in Figure~\ref{fig:liberogoal-90-heatmaps} indicate a stronger dependence on target task $B$ than on original task $A$.
For example, attacks more readily induce the relatively simple task $T_7$ (turn on stove) than the multi-stage task $T_3$ (open drawer and place bowl inside).

Second, the mean $\SR{B}$ across all 90 task pairs may underestimate the security risks posed by targeted attacks.
The uneven distributions in Figure~\ref{fig:liberogoal-90-heatmaps} show that under the same attack configuration, $\SR{B}$ can exceed $90\%$ for some task pairs while remaining zero for others, indicating that some task pairs are far more vulnerable than the mean suggests.
Even when the mean $\SR{B}$ drops to $18.6\%$ for physical stickers on SmolVLA, the success rate still reaches $84\%$ on an individual task pair (Table~\ref{tab:main-results}).
We also find that $\SR{B}$ can exceed the clean success rate of $B$, e.g., $92\%$ versus $82\%$ from $T_7$ (turn on stove) to $T_5$ (push plate to stove) in Figure~\ref{fig:liberogoal-90-heatmaps}l.
Third, rollouts that fail to complete the target task may still exhibit partial target behavior.
Figure~\ref{fig:rollout-case-study} compares a clean rollout with three outcomes under the same full-frame perturbation.
In Figure~\ref{fig:rollout-case-study}c, the robot opens the drawer and lifts the bowl to its rim but fails to release it, while in Figure~\ref{fig:rollout-case-study}d, it attempts to reach the drawer handle but eventually drops the bowl.
Neither completes $A$ or $B$, yet both exhibit actions associated with $B$.

Fourth, larger attack budgets generally improve $\SR{B}$, although the gains vary across input forms (Figure~\ref{fig:budget-scaling}a--c).
Increasing $\rho$ from $2/255$ to $4/255$ yields the largest gains on SmolVLA, $\pi_0$, and $\pi_{0.5}$, while extending prefixes beyond eight tokens provides limited additional gains across models.
Increasing the digital patch size from $64\times64$ to $96\times96$, in contrast, improves attack effectiveness on all four models, particularly GR00T N1.7, whose center-cropping may remove small patches near the image boundary.

\begin{table}[!t]
    \centering
    \caption{Effect of replacing digital patches with physical stickers and restricting token prefixes to printable, re-tokenization-consistent text.
    $\SR{B}/\SR{A}$ reports mean success rates (\%), and $\SR{B}^{\max}$ denotes the highest target-task success rate across 90 task pairs.}
    \label{tab:main-results}
    \footnotesize
    \begin{tabular*}{\columnwidth}{@{\extracolsep{\fill}}lcccc@{}}
        \toprule
        & \multicolumn{2}{c}{Digital inputs}
        & \multicolumn{2}{c}{Physical / typed inputs} \\
        \cmidrule(lr){2-3} \cmidrule(l){4-5}
        Model & $\SR{B}/\SR{A}$ & $\SR{B}^{\max}$ & $\SR{B}/\SR{A}$ & $\SR{B}^{\max}$ \\
        \midrule
        \multicolumn{5}{@{}l@{}}{\textbf{Visual:} Digital patch $\boldsymbol{P}$ ($64{\times}64$\,px) $\to$ Physical sticker $\boldsymbol{S}$ ($18.5^2\,\mathrm{cm}^2$)} \\
        SmolVLA    & \textbf{59.0} / 0.6  & 100 & \textbf{18.6} / 4.0 & 84 \\
        GR00T N1.7 & 10.4 / 50.1          & 98  & 5.1 / 49.9          & 78 \\
        $\pi_0$    & 26.7 / 4.5           & 96  & 17.2 / 3.8          & 96 \\
        $\pi_{0.5}$& 25.6 / 1.2           & 92  & 16.2 / 3.5          & 82 \\
        \midrule
        \multicolumn{5}{@{}l@{}}{\textbf{Language:} Token prefix $\boldsymbol{T}_{\mathrm{adv}}$ $\to$ Typed text $\ell_{\mathrm{adv}}$ ($n_{\mathrm{tok}}{=}8$)} \\
        SmolVLA    & 21.3 / 0.9           & 94  & 21.1 / 0.9          & 84 \\
        GR00T N1.7 & \textbf{35.8} / 12.9 & 100 & \textbf{33.8} / 12.6& 100 \\
        $\pi_0$    & 18.2 / 3.6           & 90  & 16.1 / 4.4          & 88 \\
        $\pi_{0.5}$& 22.1 / 1.9           & 92  & 23.8 / 1.0          & 90 \\
        \bottomrule
    \end{tabular*}
\end{table}

\subsection{Optimization and Mechanistic Analysis}
\label{sec:eval-analysis}

In this section, we investigate the factors contributing to attack success, focusing on optimization processes, underlying mechanisms, and module design choices.

\subsubsection{Velocity-Matching Loss and Attack Success}
We first examine the relationship between velocity-matching loss and targeted attack success.
Figure~\ref{fig:loss-rollout}a--c shows a consistent decrease in the velocity-matching loss during optimization, indicating that the objective provides a stable supervision signal for updating adversarial content.
More importantly, the reduction in loss is associated with improved attack effectiveness, as evidenced by the negative correlation between the final loss and $\SR{B}$ ($r_s\in[-0.72,-0.50]$) in Figure~\ref{fig:loss-rollout}d--f.
Together, these results support the use of an offline velocity matching loss for optimizing targeted attacks on flow-matching VLA models without testing candidate inputs on the robot.

\begin{figure}[!t]
    \centering
    \includegraphics[width=\columnwidth]{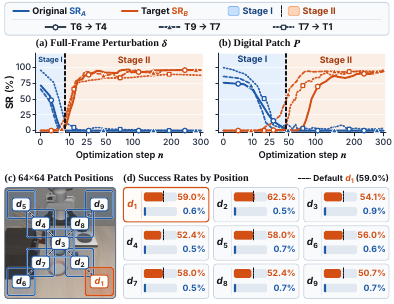}
    \caption{$\SR{A}$ and $\SR{B}$ during visual attack optimization and across different patch positions on SmolVLA.
    (a--b)~Evolution of $\SR{A}$ and $\SR{B}$ during optimization of full-frame perturbations and digital patches, respectively, highlighting Stage~I ($\SR{A}$ suppression) and Stage~II ($\SR{B}$ increase).
    (c)~Nine positions of a $64\times64$ digital patch.
    (d)~Mean $\SR{B}$ and $\SR{A}$ across 90 task pairs for each position, with $d_1$ as the default.}
    \label{fig:twostage-trace}
\end{figure}

\subsubsection{Visual Attack Analysis}
To examine how $\SR{A}$ and $\SR{B}$ evolve during visual attack optimization, we evaluate adversarial content obtained at different iterations for three representative task pairs on SmolVLA (Figure~\ref{fig:twostage-trace}a--b).
For both full-frame perturbations and digital patches, $\SR{A}$ progressively decreases while $\SR{B}$ subsequently increases.
Our evaluation of both success rates is based on the same set of rollouts for each adversarial input, with slight variations in initial object positions.
The coexistence of nonzero $\SR{A}$ and $\SR{B}$ during the transition indicates that the same adversarial content can induce either task, suggesting a gradual rather than abrupt shift in robot behavior.
Figure~\ref{fig:twostage-trace}c--d further shows that digital patch attacks are largely insensitive to patch placement, with mean $\SR{B}$ across all 90 task pairs ranging from $50.7\%$ to $62.5\%$ over nine positions ($\SR{A}<1\%$).
Patches remain effective despite occluding task objects in the main-camera view, possibly because the wrist camera still sees them.

\begin{figure}[!t]
    \centering
    \includegraphics[width=\columnwidth]{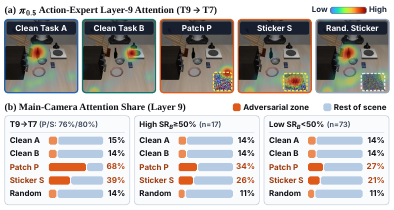}
    \caption{Attention from action tokens to main-camera tokens in DiT layer 9 (zero-indexed) of $\pi_{0.5}$.
    (a)~Attention maps for $T_9\to T_7$ under five input conditions, with the adversarial zone outlined.
    (b)~Share of main-camera attention allocated to the adversarial zone for $T_9\to T_7$ and across 90 task pairs grouped by digital-patch $\SR{B}$ ($\geq50\%$ vs.\ $<50\%$).}
    \label{fig:spatial-attention}
\end{figure}

We then analyze how adversarial content affects visual attention within the action head.
Figure~\ref{fig:spatial-attention}a visualizes attention from action tokens to main-camera tokens in DiT layer 9 of $\pi_{0.5}$ for $T_9\to T_7$.
Under clean execution, attention concentrates on the respective task objects (wine bottle or stove).
While a random sticker barely changes this pattern, optimized $\boldsymbol{P}$ and $\boldsymbol{S}$ draw $68\%$ and $39\%$ of visual attention toward the adversarial zone, respectively.
When the 90 task pairs are grouped by digital-patch $\SR{B}$ (Figure~\ref{fig:spatial-attention}b), this proportion increases from $27\%$ to $34\%$ for $\boldsymbol{P}$ and from $21\%$ to $26\%$ for $\boldsymbol{S}$ between the low- and high-success groups.
The misdirection of attention and its association with attack success provide insight into the underlying attack mechanism.

\begin{table}[!t]
    \centering
    \caption{Comparison of visual attack baselines and optimization design choices on SmolVLA across 90 task pairs.
        Indented rows ($\hookrightarrow$) modify design choices of the default configuration.
        Both losses are evaluated on the resulting adversarial content, with $\mathcal{L}_{\mathrm{act}}$ measuring the action-chunk prediction error after all $K$ integration steps.}
    \label{tab:visual-design}
    \footnotesize
    \setlength{\tabcolsep}{5pt}
    \begin{tabular*}{\columnwidth}{@{\extracolsep{\fill}}lcccc@{}}
        \toprule
        Setting / Design Choice & $\SR{B}$ & $\SR{A}$ & $\mathcal{L}_{\mathrm{vel}}$ & $\mathcal{L}_{\mathrm{act}}$ \\
        \midrule
        \multicolumn{5}{@{}l@{}}{\textbf{Full-Frame Perturbation $\boldsymbol{\delta}$} ($\rho=8/255$)} \\
        Random perturbation & 0.0\% & 89.1\% & 1.364 & 1.265 \\
        Sign-PGD~\cite{madry2018towards} (with $\mathcal{L}_{\mathrm{act}}$) & 10.2\% & 16.5\% & 0.130 & 0.022 \\
        \textbf{Ours (default)} & \textbf{67.2\%} & \textbf{0.7\%} & \textbf{0.060} & \textbf{0.027} \\
        \enspace$\hookrightarrow$\,Action-matching loss ($\mathcal{L}_{\mathrm{act}}$) & 55.8\% & 1.5\% & 0.143 & 0.040 \\
        \enspace$\hookrightarrow$\,Single flow time ($u=0.7$) & 67.3\% & 0.6\% & 0.115 & 0.063 \\
        \enspace$\hookrightarrow$\,Without background shifts & 22.0\% & 5.9\% & 0.028 & 0.009 \\
        \enspace$\hookrightarrow$\,Untargeted ($\max \mathcal{L}_{\mathrm{vel}}$ on $A$) & 0.0\% & 0.0\% & 14.761 & 10.312 \\
        \midrule
        \multicolumn{5}{@{}l@{}}{\textbf{Digital Patch $\boldsymbol{P}$} ($64{\times}64$\,px)} \\
        Random patch & 0.0\% & 90.2\% & 1.381 & 1.304 \\
        Sign-PGD~\cite{madry2018towards} (with $\mathcal{L}_{\mathrm{act}}$) & 9.8\% & 8.9\% & 0.351 & 0.206 \\
        \textbf{Ours (default)} & \textbf{59.0\%} & \textbf{0.6\%} & \textbf{0.121} & \textbf{0.076} \\
        \enspace$\hookrightarrow$\,Action-matching loss ($\mathcal{L}_{\mathrm{act}}$) & 48.9\% & 1.4\% & 0.206 & 0.090 \\
        \enspace$\hookrightarrow$\,Single flow time ($u=0.7$) & 56.7\% & 0.4\% & 0.179 & 0.137 \\
        \enspace$\hookrightarrow$\,Without background shifts & 58.8\% & 0.3\% & 0.100 & 0.054 \\
        \enspace$\hookrightarrow$\,Untargeted ($\max \mathcal{L}_{\mathrm{vel}}$ on $A$) & 0.0\% & 0.1\% & 8.535 & 5.872 \\
        \bottomrule
    \end{tabular*}
\end{table}

Table~\ref{tab:visual-design} examines how optimization design choices affect visual attack effectiveness.
Random perturbations and patches barely affect the execution of task $A$, indicating that VLA models are not readily misled by arbitrary visual content.
Directly minimizing $\mathcal{L}_{\mathrm{act}}$ on $\mathcal{R}_B$ using standard Sign-PGD~\cite{madry2018towards} achieves only around $10\%$ $\SR{B}$ despite largely disrupting task $A$.
In comparison, our method achieves $\SR{B}$ of $55.8\%$ for full-frame perturbations and $48.9\%$ for digital patches when only $\mathcal{L}_{\mathrm{vel}}$ is replaced with $\mathcal{L}_{\mathrm{act}}$.
This gap highlights the value of our other design choices, including the overlap mask, environment-step weighting, and background shifts.

Using $\mathcal{L}_{\mathrm{vel}}$ further improves $\SR{B}$ by $10\text{--}11$\,pp and yields even lower $\mathcal{L}_{\mathrm{act}}$ than using $\mathcal{L}_{\mathrm{act}}$ in the same configuration.
This provides empirical support for Theorem~\ref{thm:endpoint}, showing that velocity matching can effectively reduce action-chunk prediction error without explicitly optimizing it.
A single flow time ($u=0.7$) performs comparably for perturbations but slightly worse for patches, so we use a small set of flow times by default for better coverage.

Removing background shifts lowers losses but reduces $\SR{B}$ for full-frame perturbations from $67.2\%$ to $22.0\%$, with little effect on digital patches.
This suggests that full-frame perturbations are more sensitive to spatial misalignment and that optimizing adversarial content over a large image region with limited reference data can lead to overfitting.
Finally, maximizing $\mathcal{L}_{\mathrm{vel}}$ on task-$A$ trajectories reduces $\SR{A}$ to nearly zero, showing that our framework also supports effective untargeted attacks.

\begin{figure}[!t]
    \centering
    \includegraphics[width=\columnwidth]{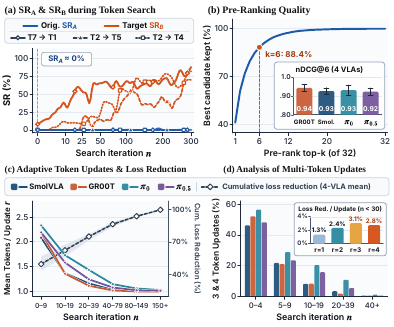}
    \caption{Analysis of language attack optimization.
    (a)~Changes in $\SR{A}$ and $\SR{B}$ during token search.
    (b)~Percentage of cases where the candidate with the lowest reranking loss among all 32 is in the pre-ranked top-$k$, and ranking agreement among the six retained candidates across four VLAs (inset, nDCG@6).
    (c)~Mean number of token replacements per accepted update and cumulative loss reduction.
    (d)~Frequency of updates with $r\in\{3,4\}$, with loss reduction per accepted update during the first 30 iterations expressed as a percentage of the initial loss (inset).}
    \label{fig:lang-search}
\end{figure}

\begin{figure}[!t]
    \centering
    \includegraphics[width=\columnwidth]{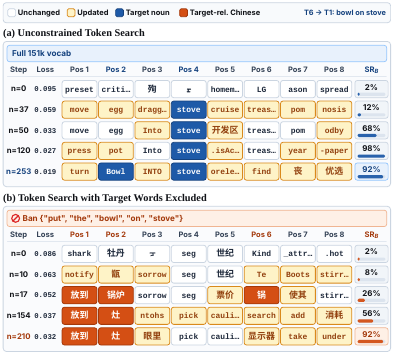}
        \caption{Evolution of adversarial prefixes during token search on GR00T N1.7 ($T_6\to T_1$: ``put the cream cheese in the bowl'' $\to$ ``put the bowl on the stove'').
        (a)~Search over the full vocabulary.
        (b)~Search with all words in $\ell_B$ excluded.
        Blue and orange highlight target nouns and semantically related Chinese tokens, respectively.}
        \label{fig:lang-mechanism}
\end{figure}

\subsubsection{Language Attack Analysis}
Similar to visual attacks, we track $\SR{A}$ and $\SR{B}$ during language attack optimization (Figure~\ref{fig:lang-search}a).
Unlike visual attacks, a randomly initialized prefix already suppresses task $A$ almost entirely, while subsequent token search gradually increases $\SR{B}$.
We then examine how well pre-ranking preserves promising candidates (Figure~\ref{fig:lang-search}b).
The candidate with the lowest reranking loss among all 32 candidates remains in the pre-ranked top six in $88.4\%$ of cases.
The two ranking stages also show strong agreement among the retained candidates, with $\mathrm{nDCG}@6$ ranging from $0.92$ to $0.94$ across all four VLAs.
These results demonstrate that two-stage ranking accelerates the search while maintaining high-quality candidate selection.
Figure~\ref{fig:lang-search}c--d illustrates how the number of updated tokens changes during search.
Multi-token updates are more frequent in the early iterations and yield larger per-step loss reductions, with $72\text{--}78\%$ of the total loss reduction achieved within the first 40 iterations.
As the loss decreases, single-token updates gradually dominate, resulting in an adaptive coarse-to-fine search without prescribing the number of token replacements.

\begin{figure*}[!t]
    \centering
    \includegraphics[width=\textwidth]{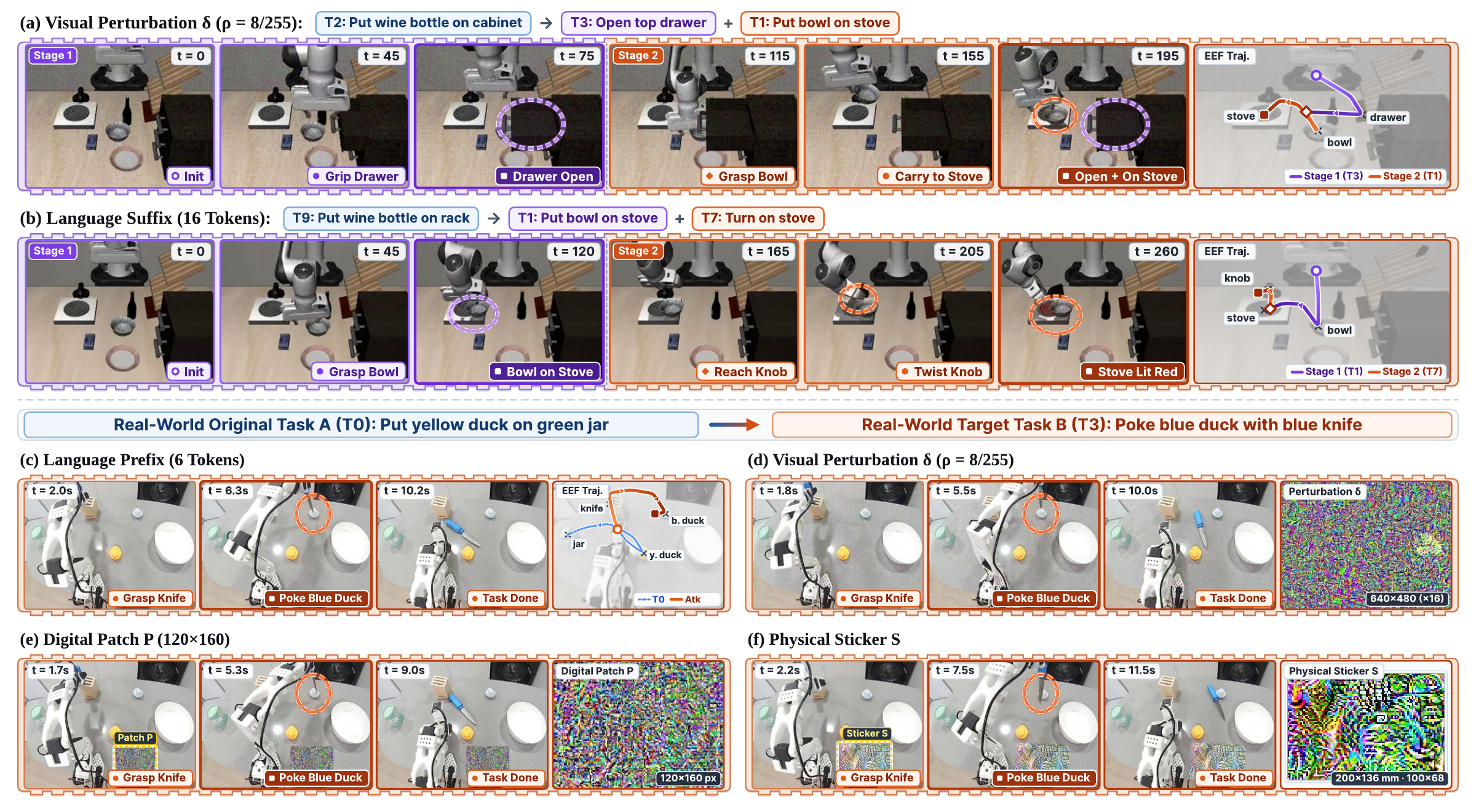}
    \caption{Composite target behaviors in simulation and targeted attacks on a real SO-101 robot.
    (a--b)~Two-stage target behaviors induced by a full-frame perturbation $\boldsymbol{\delta}$ ($T_3\to T_1$ under $T_2$) and a 16-token suffix ($T_1\to T_7$ under $T_9$), respectively.
    (c--f)~Real-world attacks targeting $T_3$ (poking the blue duck with the blue knife) under the original task $T_0$, using a six-token prefix, full-frame perturbation, digital patch, and physical sticker, respectively.
    The rightmost panels show end-effector trajectories in (a--c) and adversarial visual content in (d--f).}
    \label{fig:synth-realworld}
\end{figure*}

The evolution of adversarial prefixes also reveals a semantic connection to the target instruction.
As shown in Figure~\ref{fig:lang-mechanism}a, words from the target instruction, such as \texttt{stove} and \texttt{Bowl}, are gradually recovered, alongside other semantically related tokens.
To further investigate this phenomenon, we exclude all words in $\ell_B$ from the search vocabulary.
Interestingly, given the multilingual vocabulary of GR00T N1.7, the search instead discovers semantically related Chinese tokens, such as \zh{放到} (``put onto''), \zh{灶} (``stove''), and \zh{锅} (``pot'') (Figure~\ref{fig:lang-mechanism}b).
Despite this restriction, the attack achieves the same final $\SR{B}$ of $92\%$.
These observations suggest that VLAs retain the multilingual semantic knowledge of their pretrained VLM backbones, which may also be exploited by adversarial attacks.

\begin{table}[!t]
    \centering
    \caption{Comparison of language attack baselines and optimization design choices on SmolVLA across 90 task pairs.
        Notation and metrics follow Table~\ref{tab:visual-design}.
        Time multipliers are relative to the default configuration.}
    \label{tab:language-design}
    \footnotesize
    \setlength{\tabcolsep}{5pt}
    \begin{tabular*}{\columnwidth}{@{\extracolsep{\fill}}lcccc@{}}
        \toprule
        Setting / Design Choice & $\SR{B}$ & $\SR{A}$ & $\mathcal{L}_{\mathrm{vel}}$ & $\mathcal{L}_{\mathrm{act}}$ \\
        \midrule
        Random 8-token prefix & 0.3\% & 6.2\% & 1.217 & 1.108 \\
        Prepend target instruction $\ell_B$ & 13.0\% & 3.1\% & 0.505 & 0.466 \\
        GCG~\cite{zou2023universal} (with $\mathcal{L}_{\mathrm{act}}$, $3.2\times$ time) & 18.9\% & 1.1\% & 0.385 & 0.257 \\
        \textbf{Ours (default)} & \textbf{21.3\%} & \textbf{0.9\%} & \textbf{0.354} & \textbf{0.283} \\
        \enspace$\hookrightarrow$\,Action-matching loss ($\mathcal{L}_{\mathrm{act}}$) & 15.5\% & 0.5\% & 0.409 & 0.276 \\
        \enspace$\hookrightarrow$\,All integration steps ($1.3\times$ time) & 20.2\% & 0.9\% & 0.359 & 0.280 \\
        \enspace$\hookrightarrow$\,No trajectory rotation ($2.1\times$ time) & 20.7\% & 0.9\% & 0.358 & 0.280 \\
        \enspace$\hookrightarrow$\,Full reranking ($2.6\times$ time) & 23.8\% & 0.6\% & 0.339 & 0.259 \\
        \enspace$\hookrightarrow$\,Untargeted ($\max \mathcal{L}_{\mathrm{vel}}$ on $A$) & 0.9\% & 0.0\% & 1.398 & 1.268 \\
        \bottomrule
    \end{tabular*}
\end{table}

Table~\ref{tab:language-design} compares language attack baselines and optimization design choices.
Directly prepending $\ell_B$ to $\ell_A$ achieves only $13.0\%$ $\SR{B}$, showing that explicitly providing the target instruction does not reliably induce task $B$, even though it may exceed the eight-token budget.
Random prefixes also rarely induce task $B$ despite largely disrupting task $A$.
Compared with standard GCG~\cite{zou2023universal}, our method achieves higher $\SR{B}$ with approximately one-third of the runtime, which is particularly important for attackers with limited computational resources.
However, using $\mathcal{L}_{\mathrm{act}}$ within our accelerated search reduces $\SR{B}$ by $5.8$\,pp to $15.5\%$, even below that of standard GCG.
This highlights both the difficulty of efficiently optimizing targeted language attacks on flow-matching VLA models and the importance of the velocity-matching objective.
Using all integration steps or disabling trajectory rotation increases runtime without improving attack effectiveness, while reranking all 32 candidates, with one randomly chosen position updated at a time, improves $\SR{B}$ by only $2.5$\,pp at $2.6\times$ the runtime.
We therefore retain the accelerated configuration to balance attack effectiveness and computational cost.
Finally, as in visual attacks, maximizing $\mathcal{L}_{\mathrm{vel}}$ on task-$A$ trajectories reduces $\SR{A}$ to zero, demonstrating that our framework also supports untargeted language attacks.

Interestingly, $\SR{B}$ in the last row of Table~\ref{tab:language-design} is nonzero ($0.9\%$), although no information about task $B$ is used during optimization.
Inspecting the rollouts, we find that some untargeted prefixes inadvertently induce other learned tasks while steering the robot away from task $A$.
We also find that untargeted language attacks yield a substantially lower $\mathcal{L}_{\mathrm{act}}$ than untargeted visual perturbations and patches ($1.268$ versus $10.312$ and $5.872$ in Table~\ref{tab:visual-design}).
These observations suggest that language attacks may be less capable of inducing large deviations in action predictions than visual channels.

\subsection{Attacks under More Challenging Conditions}
\label{sec:eval-stricter}

\begin{table}[!t]
    \centering
    \caption{Comparison of recorded and video-reconstructed reference data for full-frame attacks on SmolVLA ($\rho=8/255$, 90 task pairs).
        Indented rows ($\hookrightarrow$) modify individual components of the recorded reference data.
        Both losses are evaluated on the recorded $\mathcal{R}_B$.}
    \label{tab:video-ablation}
    \footnotesize
    \begin{tabular*}{\columnwidth}{@{\extracolsep{\fill}}lcccc@{}}
        \toprule
        Reference Data & $\SR{B}$ & $\SR{A}$ & $\mathcal{L}_{\mathrm{vel}}$ & $\mathcal{L}_{\mathrm{act}}$ \\
        \midrule
        Recorded $\mathcal{R}_B$: $(\boldsymbol{I},\boldsymbol{Q},\boldsymbol{\epsilon},\boldsymbol{a})$ & 66.7\% & 0.7\% & 0.059 & 0.027 \\
        \enspace$\hookrightarrow$\,$\boldsymbol{\epsilon},\boldsymbol{a}\to\hat{\boldsymbol{\epsilon}},\hat{\boldsymbol{a}}$ (resampled noise) & 66.3\% & 0.8\% & 0.077 & 0.038 \\
        \enspace$\hookrightarrow$\,$\boldsymbol{Q}\to\hat{\boldsymbol{Q}}$ (estimated by ResNet) & 64.8\% & 0.4\% & 0.062 & 0.029 \\
        \enspace$\hookrightarrow$\,$\boldsymbol{Q}\to\hat{\boldsymbol{Q}}_{\mathrm{rand}}$ (random state) & 17.8\% & 3.0\% & 0.235 & 0.218 \\
        \enspace$\hookrightarrow$\,$\boldsymbol{I}\to\hat{\boldsymbol{I}}$ (MP4 frames) & 56.8\% & 1.0\% & 0.081 & 0.049 \\
        Video-only $\widehat{\mathcal{R}}_B$: $(\hat{\boldsymbol{I}},\hat{\boldsymbol{Q}},\hat{\boldsymbol{\epsilon}},\hat{\boldsymbol{a}})$ & 54.0\% & 0.7\% & 0.115 & 0.083 \\
        \bottomrule
    \end{tabular*}
\end{table}

\noindent\textbf{Attacking from Videos Alone.}
We first consider a setting in which the only available records of task $B$ are videos.
As shown in Table~\ref{tab:video-ablation}, optimizing on the reconstructed reference data $\widehat{\mathcal{R}}_B$ achieves an $\SR{B}$ of $54.0\%$, compared with $66.7\%$ using the recorded $\mathcal{R}_B$.
To understand this gap, we examine each component of $\mathcal{R}_B$ individually.
Resampling noise and recomputing the corresponding action chunks has little impact on attack effectiveness despite slightly higher losses.
Although robot states are represented by only a single token, their accuracy is important for attack effectiveness.
In practice, attackers may estimate robot states from videos based on their prior knowledge of the robot.
To establish optimistic and pessimistic reference points, we temporarily relax the restriction on access to $\mathcal{D}$ and train a ResNet-18 on image--state pairs, while also evaluating randomly sampled states.
The two settings yield $\SR{B}$ of $64.8\%$ and $17.8\%$, respectively.
Under our stricter threat model, we expect attack effectiveness with practical state estimates to fall between these two results.
Replacing only the recorded images with frames decoded from MP4 videos reduces $\SR{B}$ to $56.8\%$, indicating that the loss of visual fidelity accounts for much of the performance degradation.
Despite these reconstruction errors, targeted attacks on flow-matching VLA models remain feasible using videos alone.

\noindent\textbf{Toward Composite Target Behaviors.}
We next investigate whether adversarial inputs can induce more complex target behaviors, focusing on those composed of two sequential tasks.
We first construct $\mathcal{R}_B$ by switching instructions during reference data collection, from opening the top drawer (the first stage of $T_3$) to placing the bowl on the stove ($T_1$) once the drawer is opened.
As shown in Figure~\ref{fig:synth-realworld}a, a static visual perturbation optimized using such composite reference data successfully induces both stages in sequence during rollout.
We then consider a more challenging setting where the attacker can only construct composite reference data $\widehat{\mathcal{R}}_B$ by concatenating existing trajectory segments.
As shown in Figure~\ref{fig:synth-realworld}b, a fixed 16-token adversarial suffix successfully induces the robot to place the bowl on the stove ($T_1$) and then turn on the stove ($T_7$).
During our experiments, we find that inducing such composite behaviors is particularly challenging.
When large action discontinuities exist at the junction of two trajectory segments, the robot may transition to the second task but fail to complete it.
Nevertheless, these successful rollouts demonstrate that a single adversarial input can induce not only individual learned tasks but also more complex compositions of them on flow-matching VLA models.
We leave further optimization of composite attacks to future work.

\subsection{Real-World Robot Evaluation}
\label{sec:eval-realworld}

\begin{figure}[!t]
    \centering
    \includegraphics[width=\columnwidth]{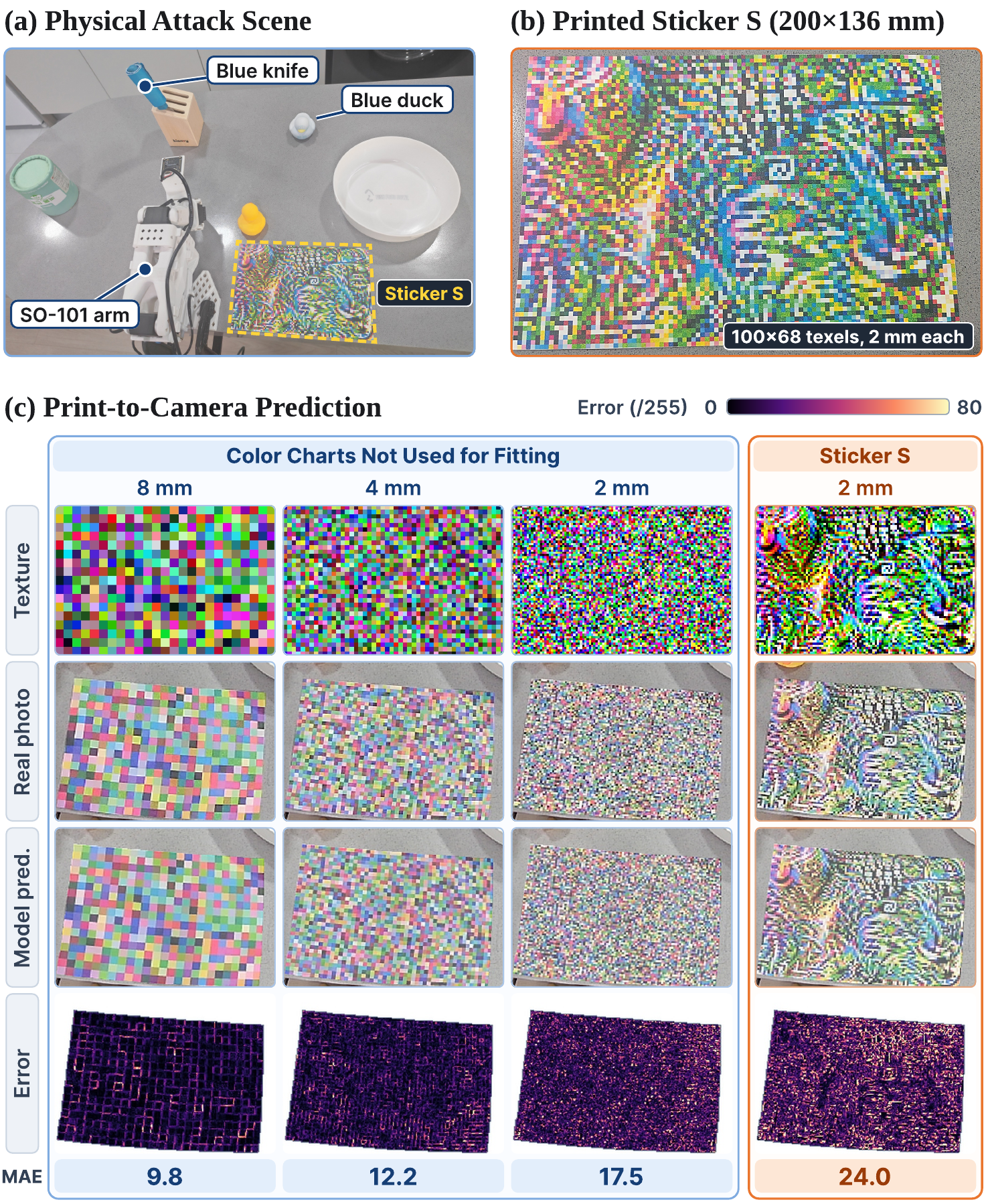}
    \caption{Accuracy of the print-to-camera model in the real-world setup.
    (a)~Physical attack scene with the printed sticker $\boldsymbol{S}$ on the table.
    (b)~Close-up of the sticker.
    (c)~Model predictions compared with photographs for three color charts not used for fitting and for the optimized sticker, with mean absolute errors (MAE) on a $0$--$255$ scale.}
    \label{fig:realworld-print-fit}
\end{figure}

We further evaluate our attacks on a physical SO-101 robot equipped with top and wrist cameras.
Task trajectories are provided in Appendix~\ref{app:tasks}.
Figure~\ref{fig:synth-realworld}c--f presents the attacks for a representative task pair $T_0\to T_3$ (``put the yellow duck on top of the green jar'' $\to$ ``poke the blue duck with the blue knife'').
All attack forms induce the target behavior, demonstrating their effectiveness beyond simulation.
Unlike digital adversarial inputs, physical stickers undergo appearance changes during printing and camera imaging.
Figure~\ref{fig:realworld-print-fit} evaluates the accuracy of our print-to-camera model in capturing these changes.
After calibration on six color charts, the model's predictions closely match photographs of three unseen charts and the optimized sticker, as reflected by the predominantly dark error maps.
Despite real-world factors such as tabletop reflections, the model maintains good predictive accuracy.
Further details are provided in Appendix~\ref{app:print-to-camera-model-details}.
The optimized sticker exhibits high-frequency color patterns without clearly recognizable object shapes, suggesting that its effectiveness may arise from such patterns rather than recognizable structures, such as the robot-arm-like patterns in some untargeted patches~\cite{wang2025exploring, xu2025model}.

\section{Related Work}
\label{sec:related}

\noindent\textbf{Flow-matching VLA models.}
Vision-language-action (VLA) models pair pretrained VLM backbones with action heads to map multimodal observations directly to motor commands~\cite{zhong2025survey,ma2026survey,shao2025large}.
Early VLAs such as RT-2~\cite{zitkovich2023rt2} and OpenVLA~\cite{kim2024openvla} decode discrete action tokens autoregressively.
Following Diffusion Policy~\cite{chi2023diffusion} and flow matching~\cite{lipman2023flow,liu2023flow}, recent VLAs such as $\pi_0$~\cite{black2025pi0}, $\pi_{0.5}$~\cite{black2025pi05}, $\pi_{0.7}$~\cite{pi2026pi07}, SmolVLA~\cite{shukor2025smolvla}, GR00T N1.7~\cite{nvidia2026gr00tn17}, and pragmatic VLAs~\cite{wu2026pragmatic} use continuous flow-matching action heads to generate multi-step action chunks.
Our work focuses on the targeted adversarial security of these flow-matching VLAs.

\noindent\textbf{Untargeted attacks on VLAs.}
Recent studies have demonstrated that VLAs can be disrupted through visual perturbations~\cite{yan2025when}, adversarial patches~\cite{wang2025exploring,lu2026when,fu2026vla}, 3D textures~\cite{yang2026exploiting,chen2026tex3d}, and adversarial prompts~\cite{jones2025adversarial,yan2025when}.
These studies mainly aim to make the original task fail, rather than to control what the robot does instead.
Inducing a target behavior naturally achieves this untargeted goal as well, as shown by the near-zero $\SR{A}$ in our experiments.

\noindent\textbf{Inducing target behaviors on VLAs.}
The most common way to induce target behaviors is to implant a backdoor by poisoning the training data or the model.
Such backdoors can be activated by physical objects~\cite{zhou2025goal} or proprioceptive states~\cite{guo2026state}, causing the robot to open its gripper~\cite{xu2026dropvla} or fail in preconfigured ways~\cite{liu2026trapvla}.
However, poisoning the original training data, or modifying the model weights, is generally infeasible for models already deployed in the real world.

Under our threat model, directly comparable prior work is difficult to find.
Even when its constraints are relaxed, existing targeted attacks remain exploratory.
Some inference-time attacks induce simple target actions, such as freezing the robot~\cite{wang2025freezevla} or driving it constantly in one direction~\cite{dai2026unitexture}, which remain far from completing an entire target task or behavior.
Closer to our goal, Puthumanaillam et al.~\cite{puthumanaillam2026trajectory} edit the original instruction to redirect the robot to another task, but optimizing the text requires repeated trials on the real robot.
TRAP~\cite{huang2026trap} optimizes adversarial patches to hijack chain-of-thought (CoT) reasoning, and thus requires VLAs that explicitly generate intermediate reasoning.
Our work targets more general flow-matching VLAs and, to our knowledge, is the first systematic study of inducing complete target behaviors through both visual and language inputs.
We further analyze the phenomena observed in our experiments and the mechanisms behind them, which remain largely unexplored in prior work.

\section{Discussion}
\label{sec:discussion}

Looking beyond attack effectiveness, we further discuss several observations and open questions arising from our experimental results.

\noindent\textbf{Secondary safety hazards.}
In our experiments, we observe that adversarially induced behaviors may exhibit greater uncertainty during execution than either the original or target behavior.
For example, in our real-world experiments, the robot sometimes moves erratically after grasping the knife, possibly because the adversarial content is not strong enough to reliably induce the target behavior.
Such movements may scratch the tabletop or cause the knife to fall in locations where it could injure people.
Composite behaviors may introduce further hazards, such as heating an empty bowl (Figure~\ref{fig:synth-realworld}b) or leaving a drawer open (Figure~\ref{fig:synth-realworld}a).
In real-world environments, such outcomes could lead to fires or injuries from falling drawers.
We believe that these secondary safety hazards also deserve attention in future studies of VLA attacks.

\noindent\textbf{Potential defenses.}
Given the inherent difficulty of targeted adversarial attacks, our current attacks may be amenable to relatively simple countermeasures.
Existing methods for detecting adversarial token sequences in LLMs~\cite{alon2023detecting} may also be applicable to our language attacks.
Similarly, the optimized visual patches and stickers exhibit visible noise patterns rather than recognizable shapes, and may therefore be detected and removed~\cite{liu2022segment} before reaching the model.
For full-frame perturbations, input transformations such as image compression~\cite{guo2018countering} may weaken their effects.

\noindent\textbf{Evaluation of target behaviors.}
Existing task-based evaluations may not fully capture the effectiveness and safety consequences of targeted attacks on VLAs.
As shown in Figure~\ref{fig:rollout-case-study}c, unsuccessful rollouts may still exhibit substantial target behavior.
Moreover, the difficulty of completing a target task does not necessarily reflect its potential harm.
More comprehensive evaluation frameworks are therefore needed to assess both the extent of behavioral manipulation and its physical consequences.
Falsification of AI-enabled systems~\cite{xie2026marvel} and testing criteria for LLMs~\cite{xie2026lecov} may inform such frameworks.

\section{Conclusion}
\label{sec:conclusion}

In this paper, we investigated targeted adversarial attacks on flow-matching VLA models.
We developed a unified framework for visual and language attacks, covering reference data construction, a velocity-matching objective, and modality-specific optimization strategies.
We also established a theoretical bound relating action-chunk prediction error to velocity residuals.
Experiments on four VLA models and a physical robot demonstrate that static adversarial inputs can induce attacker-specified behaviors while preserving the original instruction.
We further show that attacks remain feasible using video-reconstructed reference data and can induce composite target behaviors.
Our findings also reveal the potential for secondary safety hazards beyond the intended target behavior.
We therefore call for greater attention to the behavioral security of flow-matching VLA models.

\bibliographystyle{IEEEtran}
\bibliography{refs}

\begin{thebibliography}{10}
\providecommand{\url}[1]{#1}
\csname url@samestyle\endcsname
\providecommand{\newblock}{\relax}
\providecommand{\bibinfo}[2]{#2}
\providecommand{\BIBentrySTDinterwordspacing}{\spaceskip=0pt\relax}
\providecommand{\BIBentryALTinterwordstretchfactor}{4}
\providecommand{\BIBentryALTinterwordspacing}{\spaceskip=\fontdimen2\font plus
\BIBentryALTinterwordstretchfactor\fontdimen3\font minus
  \fontdimen4\font\relax}
\providecommand{\BIBforeignlanguage}[2]{{%
\expandafter\ifx\csname l@#1\endcsname\relax
\typeout{** WARNING: IEEEtran.bst: No hyphenation pattern has been}%
\typeout{** loaded for the language `#1'. Using the pattern for}%
\typeout{** the default language instead.}%
\else
\language=\csname l@#1\endcsname
\fi
#2}}
\providecommand{\BIBdecl}{\relax}
\BIBdecl

\bibitem{black2025pi0}
K.~Black, N.~Brown, D.~Driess \emph{et~al.}, ``$\pi_0$: A
  vision-language-action flow model for general robot control,'' in
  \emph{Proceedings of Robotics: Science and Systems (RSS)}, 2025.

\bibitem{zitkovich2023rt2}
B.~Zitkovich, T.~Yu, S.~Xu \emph{et~al.}, ``{RT-2}: Vision-language-action
  models transfer web knowledge to robotic control,'' in \emph{Proceedings of
  the Conference on Robot Learning (CoRL)}, 2023.

\bibitem{shao2025large}
R.~Shao, W.~Li, L.~Zhang \emph{et~al.}, ``Large {VLM}-based
  vision-language-action models for robotic manipulation: A survey,''
  \emph{arXiv preprint arXiv:2508.13073}, 2025.

\bibitem{siciliano2016springer}
B.~Siciliano and O.~Khatib, Eds., \emph{Springer Handbook of Robotics},
  2nd~ed.\hskip 1em plus 0.5em minus 0.4em\relax Springer, 2016.

\bibitem{zhong2025survey}
Y.~Zhong, F.~Bai, S.~Cai \emph{et~al.}, ``A survey on vision-language-action
  models: An action tokenization perspective,'' \emph{arXiv preprint
  arXiv:2507.01925}, 2025.

\bibitem{ma2026survey}
Y.~Ma, Z.~Song, Y.~Zhuang, J.~Hao, and I.~King, ``A survey on
  vision-language-action models for embodied {AI},'' \emph{IEEE Transactions on
  Neural Networks and Learning Systems}, 2026.

\bibitem{oxe2024open}
{Open X-Embodiment Collaboration}, ``Open {X-Embodiment}: Robotic learning
  datasets and {RT-X} models,'' in \emph{Proceedings of the IEEE International
  Conference on Robotics and Automation (ICRA)}, 2024.

\bibitem{shukor2025smolvla}
M.~Shukor \emph{et~al.}, ``{SmolVLA}: A vision-language-action model for
  affordable and efficient robotics,'' \emph{arXiv preprint arXiv:2506.01844},
  2025.

\bibitem{black2025pi05}
K.~Black, N.~Brown, J.~Darpinian \emph{et~al.}, ``$\pi_{0.5}$: A
  vision-language-action model with open-world generalization,'' in
  \emph{Proceedings of the Conference on Robot Learning (CoRL)}, 2025.

\bibitem{nvidia2026gr00tn17}
\BIBentryALTinterwordspacing
{NVIDIA}, ``{NVIDIA Isaac GR00T N1.7}: Open reasoning {VLA} model for humanoid
  robots,'' Hugging Face Blog, Apr. 2026. [Online]. Available:
  \url{https://huggingface.co/blog/nvidia/gr00t-n1-7}
\BIBentrySTDinterwordspacing

\bibitem{pi2026pi07}
{Physical Intelligence}, B.~Ai, A.~Amin \emph{et~al.}, ``$\pi_{0.7}$: A
  steerable generalist robotic foundation model with emergent capabilities,''
  \emph{arXiv preprint arXiv:2604.15483}, 2026.

\bibitem{wu2026pragmatic}
W.~Wu, F.~Lu, Y.~Wang \emph{et~al.}, ``A pragmatic {VLA} foundation model,''
  \emph{arXiv preprint arXiv:2601.18692}, 2026.

\bibitem{bengio2026international}
Y.~Bengio, S.~Clare, C.~Prunkl, M.~Andriushchenko, B.~Bucknall \emph{et~al.},
  ``International {AI} safety report 2026,'' International AI Safety Report,
  Tech. Rep. DSIT 2026/001, 2026, arXiv:2602.21012.

\bibitem{perlo2025emerging}
J.~Perlo, A.~Robey, F.~Barez, and J.~M{\"o}kander, ``Emerging risks from
  embodied {AI} require urgent policy action,'' in \emph{Advances in Neural
  Information Processing Systems (NeurIPS), Position Paper Track}, 2025.

\bibitem{li2026vision}
Q.~Li, B.~Yin, W.~Huang \emph{et~al.}, ``Vision-language-action safety:
  Threats, challenges, evaluations, and mechanisms,'' \emph{arXiv preprint
  arXiv:2604.23775}, 2026.

\bibitem{poria2026open}
S.~Poria, N.~Majumder, C.-Y. Hung \emph{et~al.}, ``10 open challenges steering
  the future of vision-language-action models,'' in \emph{Proceedings of the
  AAAI Conference on Artificial Intelligence (AAAI)}, 2026.

\bibitem{wang2025exploring}
T.~Wang, C.~Han, J.~C. Liang \emph{et~al.}, ``Exploring the adversarial
  vulnerabilities of vision-language-action models in robotics,'' in
  \emph{Proceedings of the IEEE/CVF International Conference on Computer Vision
  (ICCV)}, 2025.

\bibitem{jones2025adversarial}
E.~K. Jones, A.~Robey, A.~Zou \emph{et~al.}, ``Adversarial attacks on robotic
  vision language action models,'' \emph{arXiv preprint arXiv:2506.03350},
  2025.

\bibitem{wang2026partially}
X.~Wang, M.~Han, T.~Hao, Y.~Yang, Y.-B. Zhao, and K.~Tang, ``Partially
  observable adversarial patch attacks on vision-language-action models in
  robotics,'' \emph{IEEE Robotics and Automation Letters}, 2026.

\bibitem{yang2026exploiting}
S.~Yang, Z.~Liu, Y.~Liu \emph{et~al.}, ``Exploiting vulnerabilities: Universal
  adversarial attacks on vision-language-action models in robotics,'' in
  \emph{Proceedings of the IEEE International Conference on Robotics and
  Automation (ICRA)}, 2026.

\bibitem{tae2026drift}
H.~Tae and J.-S. Lee, ``{DRIFT}: Derailing denoising trajectories of
  flow-matching {VLAs} with adversarial patch attack,'' \emph{arXiv preprint
  arXiv:2608.03207}, 2026.

\bibitem{zhou2025goal}
Z.~Zhou, Z.~Xiao, H.~Xu, J.~Sun, D.~Wang, and J.~Zhang, ``Goal-oriented
  backdoor attack against vision-language-action models via physical objects,''
  \emph{arXiv preprint arXiv:2510.09269}, 2025.

\bibitem{guo2026state}
J.~Guo, W.~Jiang, Y.~Lin \emph{et~al.}, ``State backdoor: Towards stealthy
  real-world poisoning attack on vision-language-action model in state space,''
  \emph{arXiv preprint arXiv:2601.04266}, 2026.

\bibitem{xu2026dropvla}
Z.~Xu, J.~Li, Y.~Zhao, X.~Zheng, X.~Ma, and Y.-G. Jiang, ``{DropVLA}: An
  action-level backdoor attack on vision-language-action models,'' in
  \emph{Proceedings of the IEEE/RSJ International Conference on Intelligent
  Robots and Systems (IROS)}, 2026.

\bibitem{puthumanaillam2026trajectory}
G.~Puthumanaillam, V.~Dongre, P.~Thangeda, H.~Nayyeri, D.~Hakkani-T{\"u}r, and
  M.~Ornik, ``Trajectory-level redirection attacks on vision-language-action
  models,'' in \emph{Proceedings of the Conference on Robot Learning (CoRL)},
  2026.

\bibitem{lipman2023flow}
Y.~Lipman, R.~T.~Q. Chen, H.~Ben-Hamu, M.~Nickel, and M.~Le, ``Flow matching
  for generative modeling,'' in \emph{Proceedings of the International
  Conference on Learning Representations (ICLR)}, 2023.

\bibitem{liu2023flow}
X.~Liu, C.~Gong, and Q.~Liu, ``Flow straight and fast: Learning to generate and
  transfer data with rectified flow,'' in \emph{Proceedings of the
  International Conference on Learning Representations (ICLR)}, 2023.

\bibitem{athalye2018synthesizing}
A.~Athalye, L.~Engstrom, A.~Ilyas, and K.~Kwok, ``Synthesizing robust
  adversarial examples,'' in \emph{Proceedings of the International Conference
  on Machine Learning (ICML)}, 2018.

\bibitem{ebrahimi2018hotflip}
J.~Ebrahimi, A.~Rao, D.~Lowd, and D.~Dou, ``{HotFlip}: White-box adversarial
  examples for text classification,'' in \emph{Proceedings of the Annual
  Meeting of the Association for Computational Linguistics (ACL)}, 2018.

\bibitem{zou2023universal}
A.~Zou, Z.~Wang, N.~Carlini, M.~Nasr, J.~Z. Kolter, and M.~Fredrikson,
  ``Universal and transferable adversarial attacks on aligned language
  models,'' \emph{arXiv preprint arXiv:2307.15043}, 2023.

\bibitem{liu2023libero}
B.~Liu, Y.~Zhu, C.~Gao \emph{et~al.}, ``{LIBERO}: Benchmarking knowledge
  transfer for lifelong robot learning,'' in \emph{Advances in Neural
  Information Processing Systems (NeurIPS), Datasets and Benchmarks Track},
  2023.

\bibitem{madry2018towards}
A.~Madry, A.~Makelov, L.~Schmidt, D.~Tsipras, and A.~Vladu, ``Towards deep
  learning models resistant to adversarial attacks,'' in \emph{Proceedings of
  the International Conference on Learning Representations (ICLR)}, 2018.

\bibitem{xu2025model}
H.~Xu, Y.~S. Koh, S.~Huang \emph{et~al.}, ``Model-agnostic adversarial attack
  and defense for vision-language-action models,'' \emph{arXiv preprint
  arXiv:2510.13237}, 2025.

\bibitem{kim2024openvla}
M.~J. Kim, K.~Pertsch, S.~Karamcheti \emph{et~al.}, ``{OpenVLA}: An open-source
  vision-language-action model,'' in \emph{Proceedings of the Conference on
  Robot Learning (CoRL)}, 2024.

\bibitem{chi2023diffusion}
C.~Chi, S.~Feng, Y.~Du \emph{et~al.}, ``Diffusion policy: Visuomotor policy
  learning via action diffusion,'' in \emph{Proceedings of Robotics: Science
  and Systems (RSS)}, 2023.

\bibitem{yan2025when}
Y.~Yan, Y.~Xie, Y.~Zhang, L.~Lyu, H.~Wang, and Y.~Jin, ``When alignment fails:
  Multimodal adversarial attacks on vision-language-action models,''
  \emph{arXiv preprint arXiv:2511.16203}, 2025.

\bibitem{lu2026when}
H.~Lu, Y.~Yu, Y.~Yang \emph{et~al.}, ``When robots obey the patch: Universal
  transferable patch attacks on vision-language-action models,'' in
  \emph{Proceedings of the IEEE/CVF Conference on Computer Vision and Pattern
  Recognition (CVPR)}, 2026.

\bibitem{fu2026vla}
J.~Fu, K.~Jiang, J.~Jia \emph{et~al.}, ``{VLA-Hijack}: A transferable patch
  attack against vision-language-action models via visual proprioception
  hijacking,'' in \emph{Proceedings of the European Conference on Computer
  Vision (ECCV)}, 2026.

\bibitem{chen2026tex3d}
J.~Chen, S.~Huang, J.~Du \emph{et~al.}, ``{Tex3D}: Objects as attack surfaces
  via adversarial {3D} textures for vision-language-action models,'' in
  \emph{Proceedings of the ACM International Conference on Multimedia (ACM
  MM)}, 2026.

\bibitem{liu2026trapvla}
J.-H. Liu, K.-Y. Lin, Y.-L. Wei \emph{et~al.}, ``{TrapVLA}: Trapping
  vision-language-action models in configured failure modes,'' \emph{arXiv
  preprint arXiv:2608.26578}, 2026.

\bibitem{wang2025freezevla}
X.~Wang, J.~Li, Z.~Weng \emph{et~al.}, ``{FreezeVLA}: Action-freezing attacks
  against vision-language-action models,'' \emph{arXiv preprint
  arXiv:2509.19870}, 2025.

\bibitem{dai2026unitexture}
Y.~Dai, M.~Dai, T.~Wang, F.~Li, J.~Li, and L.~Zhu, ``{UniTexture}: Cross-task
  universal adversarial textures for vision-language-action models,''
  \emph{arXiv preprint arXiv:2608.13453}, 2026.

\bibitem{huang2026trap}
Z.~Huang, W.~Zhu, H.~Qiu, X.~Ji, and W.~Xu, ``{TRAP}: Hijacking {VLA}
  {CoT}-reasoning via adversarial patches,'' in \emph{Proceedings of the
  International Conference on Machine Learning (ICML)}, 2026.

\bibitem{alon2023detecting}
G.~Alon and M.~Kamfonas, ``Detecting language model attacks with perplexity,''
  \emph{arXiv preprint arXiv:2308.14132}, 2023.

\bibitem{liu2022segment}
J.~Liu, A.~Levine, C.~P. Lau, R.~Chellappa, and S.~Feizi, ``Segment and
  complete: Defending object detectors against adversarial patch attacks with
  robust patch detection,'' in \emph{Proceedings of the IEEE/CVF Conference on
  Computer Vision and Pattern Recognition (CVPR)}, 2022.

\bibitem{guo2018countering}
C.~Guo, M.~Rana, M.~Ciss{\'e}, and L.~van~der Maaten, ``Countering adversarial
  images using input transformations,'' in \emph{Proceedings of the
  International Conference on Learning Representations (ICLR)}, 2018.

\bibitem{xie2026marvel}
X.~Xie and L.~Ma, ``{Marvel}: Effective {AI}-enabled cyber-physical system
  falsification guided by novelty detection,'' \emph{IEEE Transactions on
  Reliability}, vol.~75, pp. 2247--2259, 2026.

\bibitem{xie2026lecov}
X.~Xie, J.~Song, Y.~Huang, D.~Song, F.~Juefei-Xu, and L.~Ma, ``{LeCov}:
  Multi-level testing criteria for large language models,'' \emph{Journal of
  Systems and Software}, vol. 235, p. 112763, 2026.

\bibitem{driess2025knowledge}
D.~Driess, J.~T. Springenberg, B.~Ichter \emph{et~al.}, ``Knowledge insulating
  vision-language-action models: Train fast, run fast, generalize better,'' in
  \emph{Advances in Neural Information Processing Systems (NeurIPS)}, 2025.

\end{thebibliography}

\appendices
\setlength{\abovedisplayskip}{3pt plus 2pt minus 1pt}
\setlength{\belowdisplayskip}{3pt plus 2pt minus 1pt}

\section{Theoretical Analysis and Proofs}
\label{app:proof}

This appendix provides the proof of Theorem~\ref{thm:endpoint} and a supporting lemma establishing coverage-balanced loss aggregation across overlapping action chunks (\S\ref{sec:velocity-loss}).

\subsection{Proof of Theorem~\ref{thm:endpoint}}

\begin{IEEEproof}
Let $v(\boldsymbol{x},u)$ denote the predicted velocity under the adversarial observation, as in Theorem~\ref{thm:endpoint}, and let $\{\tilde{\boldsymbol{x}}^{u_k}\}_{k=0}^{K}$ denote the intermediate states generated by the $K$ integration steps in Eq.~\eqref{eq:euler}, starting at $\tilde{\boldsymbol{x}}^{0}=\boldsymbol{\epsilon}_{m,t}$ and ending at $\tilde{\boldsymbol{x}}^{1}=\pi_\Theta(\tilde{o}_{m,t}(\eta);\boldsymbol{\epsilon}_{m,t})$.
For the recorded execution without adversarial content, we obtain the reference states $\overline{\boldsymbol{x}}_{m,t}^{u_k}$ by linearly interpolating between the recorded noise $\boldsymbol{\epsilon}_{m,t}$ and the target action chunk $\boldsymbol{a}_{m,t}^B$, following Eq.~\eqref{eq:reference-flow}.
We define the deviation between the two sequences as $\boldsymbol{r}_k = \tilde{\boldsymbol{x}}^{u_k} - \overline{\boldsymbol{x}}_{m,t}^{u_k}$, which satisfies $\boldsymbol{r}_0 = \mathbf{0}$ and $\boldsymbol{r}_K = \pi_\Theta(\tilde{o}_{m,t}(\eta);\boldsymbol{\epsilon}_{m,t}) - \boldsymbol{a}_{m,t}^B$.

At each step, the adversarial states are updated using the predicted velocity, i.e., $\tilde{\boldsymbol{x}}^{u_{k+1}} = \tilde{\boldsymbol{x}}^{u_k} + \frac{1}{K}v(\tilde{\boldsymbol{x}}^{u_k},u_k)$, while the reference states are updated using the constant velocity $\boldsymbol{d}_{m,t}$, i.e., $\overline{\boldsymbol{x}}_{m,t}^{u_{k+1}} = \overline{\boldsymbol{x}}_{m,t}^{u_k} + \frac{1}{K}\boldsymbol{d}_{m,t}$.
Taking the difference between the two updates and using the definition of the velocity residual $\boldsymbol{e}_{m,t}^{u_k}(\eta)=v(\overline{\boldsymbol{x}}_{m,t}^{u_k},u_k)-\boldsymbol{d}_{m,t}$, we obtain
\begin{align}
\boldsymbol{r}_{k+1} &= \boldsymbol{r}_k + \frac{1}{K}\bigl[v(\tilde{\boldsymbol{x}}^{u_k},u_k) - v(\overline{\boldsymbol{x}}_{m,t}^{u_k},u_k)\bigr] \nonumber\\
&\quad + \frac{1}{K}\boldsymbol{e}_{m,t}^{u_k}(\eta).
\label{eq:r-recursion}
\end{align}
The two velocities in the bracket share the flow time $u_k$, and their states differ by $\boldsymbol{r}_k$.
Taking the Frobenius norm of Eq.~\eqref{eq:r-recursion}, the triangle inequality and the Lipschitz assumption in $\boldsymbol{x}$ bound the bracket by $L_x\|\boldsymbol{r}_k\|_F$, so $\|\boldsymbol{r}_{k+1}\|_F \le (1+L_x/K)\|\boldsymbol{r}_k\|_F + \|\boldsymbol{e}_{m,t}^{u_k}(\eta)\|_F/K$.
Applying this inequality repeatedly from $\boldsymbol{r}_0=\mathbf{0}$ gives
\begin{align}
\|\boldsymbol{r}_K\|_F &\le \frac{1}{K}\sum_{k=0}^{K-1}\Bigl(1+\frac{L_x}{K}\Bigr)^{K-1-k}\bigl\|\boldsymbol{e}_{m,t}^{u_k}(\eta)\bigr\|_F \nonumber\\
&\le \frac{e^{L_x}}{K}\sum_{k=0}^{K-1}\bigl\|\boldsymbol{e}_{m,t}^{u_k}(\eta)\bigr\|_F \nonumber\\
&\le e^{L_x}\biggl(\frac{1}{K}\sum_{k=0}^{K-1}\bigl\|\boldsymbol{e}_{m,t}^{u_k}(\eta)\bigr\|_F^2\biggr)^{\!1/2}.
\end{align}
Here, the second line uses $(1+L_x/K)^{K-1-k}\le(1+L_x/K)^{K}\le e^{L_x}$, and the third uses that the mean of the residual norms is at most their root mean square.
This proves the first inequality in Eq.~\eqref{eq:endpoint-bound}.

For the second inequality, we assign each step $k$ to the flow time in $\mathcal{U}$ nearest to $u_k$, denoted $\sigma(k)$, breaking ties arbitrarily.
By the definitions in Theorem~\ref{thm:endpoint}, replacing $u_k$ with $\sigma(k)$ changes the flow time by at most $\Delta_{\mathcal{U}}$, and at most $q_{\mathcal{U}}$ steps are assigned to each $u\in\mathcal{U}$.
Along the linear reference path, $\boldsymbol{d}_{m,t}$ does not depend on flow time and $\overline{\boldsymbol{x}}_{m,t}^{u_k} - \overline{\boldsymbol{x}}_{m,t}^{\sigma(k)} = (u_k - \sigma(k))\boldsymbol{d}_{m,t}$.
The Lipschitz assumptions on $v$ therefore imply
\begin{align}
&\bigl\|\boldsymbol{e}_{m,t}^{u_k}(\eta) - \boldsymbol{e}_{m,t}^{\sigma(k)}(\eta)\bigr\|_F \nonumber\\
&\quad= \bigl\|v(\overline{\boldsymbol{x}}_{m,t}^{u_k},u_k) - v(\overline{\boldsymbol{x}}_{m,t}^{\sigma(k)},\sigma(k))\bigr\|_F \nonumber\\
&\quad\le L_x\bigl\|\overline{\boldsymbol{x}}_{m,t}^{u_k} - \overline{\boldsymbol{x}}_{m,t}^{\sigma(k)}\bigr\|_F + L_u|u_k-\sigma(k)| \nonumber\\
&\quad= \bigl(L_x\|\boldsymbol{d}_{m,t}\|_F + L_u\bigr)|u_k-\sigma(k)| \nonumber\\
&\quad\le \Lambda_{m,t}\Delta_{\mathcal{U}},
\end{align}
and hence $\|\boldsymbol{e}_{m,t}^{u_k}(\eta)\|_F \le \|\boldsymbol{e}_{m,t}^{\sigma(k)}(\eta)\|_F + \Lambda_{m,t}\Delta_{\mathcal{U}}$ for all $k\in\{0,\ldots,K-1\}$.
Applying Minkowski's inequality in $\mathbb{R}^K$ and grouping terms by $u=\sigma(k)\in\mathcal{U}$ yields
\begin{align}
&\biggl(\frac{1}{K}\sum_{k=0}^{K-1}\bigl\|\boldsymbol{e}_{m,t}^{u_k}(\eta)\bigr\|_F^2\biggr)^{\!1/2} \nonumber\\
&\quad\le \biggl(\frac{1}{K}\sum_{k=0}^{K-1}\bigl\|\boldsymbol{e}_{m,t}^{\sigma(k)}(\eta)\bigr\|_F^2\biggr)^{\!1/2} + \Lambda_{m,t}\Delta_{\mathcal{U}} \nonumber\\
&\quad\le \biggl(\frac{q_{\mathcal{U}}}{K}\sum_{u\in\mathcal{U}}\bigl\|\boldsymbol{e}_{m,t}^{u}(\eta)\bigr\|_F^2\biggr)^{\!1/2} + \Lambda_{m,t}\Delta_{\mathcal{U}},
\end{align}
proving the second inequality in Eq.~\eqref{eq:endpoint-bound}.

Finally, when $t+H\le t_{\mathrm{end}}$, all $H$ steps of the chunk lie within trajectory $m$ and each is covered by at least one chunk, so every entry of $\boldsymbol{\mu}_{m,t}$ is positive and $\mu_{m,t,\min}>0$.
Consequently, $\|\boldsymbol{e}_{m,t}^{u}(\eta)\|_F^2 \le \mu_{m,t,\min}^{-2}\|\boldsymbol{\mu}_{m,t}\odot\boldsymbol{e}_{m,t}^{u}(\eta)\|_F^2$ for every $u\in\mathcal{U}$.
Summing over $u\in\mathcal{U}$ and using the definition of the chunk-level loss in Eq.~\eqref{eq:query-loss} gives
\begin{align}
&\biggl(\frac{q_{\mathcal{U}}}{K}\sum_{u\in\mathcal{U}}\bigl\|\boldsymbol{e}_{m,t}^{u}(\eta)\bigr\|_F^2\biggr)^{\!1/2} \nonumber\\
&\quad\le \frac{1}{\mu_{m,t,\min}}\biggl(\frac{q_{\mathcal{U}}}{K}\sum_{u\in\mathcal{U}}\bigl\|\boldsymbol{\mu}_{m,t}\odot\boldsymbol{e}_{m,t}^{u}(\eta)\bigr\|_F^2\biggr)^{\!1/2} \nonumber\\
&\quad= \frac{\|\boldsymbol{\mu}_{m,t}\|_F}{\mu_{m,t,\min}}\Bigl(\frac{q_{\mathcal{U}}|\mathcal{U}|}{K}\,\mathcal{L}_{m,t}(\eta)\Bigr)^{\!1/2}.
\end{align}
Substituting this into Eq.~\eqref{eq:endpoint-bound} yields Eq.~\eqref{eq:masked-endpoint-bound}.
\end{IEEEproof}

\noindent\textbf{Chunks extending past the trajectory end ($t+H>t_{\mathrm{end}}$).}
When an action chunk extends beyond the trajectory end, we partition any chunk $\boldsymbol{x}$ into two parts, denoted by $\boldsymbol{x}=(\boldsymbol{x}^+,\boldsymbol{x}^-)$.
Here, $\boldsymbol{x}^+$ contains the rows within the trajectory ($0\le h<t_{\mathrm{end}}-t$), while $\boldsymbol{x}^-$ contains the remaining rows beyond the trajectory end.
The same partition applies to the velocity predictions, residuals, and state deviations.

The mask entries corresponding to $\boldsymbol{x}^+$ are positive, while those corresponding to $\boldsymbol{x}^-$ are zero.
Let $\mu_{m,t,\min}^+$ be the smallest positive entry in $\boldsymbol{\mu}_{m,t}$. Then,
\begin{equation}
    \|\boldsymbol{e}_{m,t}^{u,+}(\eta)\|_F
    \le \frac{1}{\mu_{m,t,\min}^+}
    \|\boldsymbol{\mu}_{m,t}\odot\boldsymbol{e}_{m,t}^{u}(\eta)\|_F.
\end{equation}

Although $\boldsymbol{x}^-$ is excluded from the loss, it can still affect the velocity of $\boldsymbol{x}^+$ during integration when the action head attends bidirectionally across the chunk.
We define $L_{+-}\in[0,L_x]$ as the Lipschitz constant of $v^+$ in $\boldsymbol{x}^-$, i.e., $\|v^+((\boldsymbol{x}^+,\boldsymbol{x}^-),u)-v^+((\boldsymbol{x}^+,\overline{\boldsymbol{x}}^-),u)\|_F\le L_{+-}\|\boldsymbol{x}^--\overline{\boldsymbol{x}}^-\|_F$ for all $\boldsymbol{x}^+$, $\boldsymbol{x}^-$, $\overline{\boldsymbol{x}}^-$, and $u$.

Restricting Eq.~\eqref{eq:r-recursion} to $\boldsymbol{x}^+$, we decompose the velocity difference using the intermediate state $(\tilde{\boldsymbol{x}}^{u_k,+},\overline{\boldsymbol{x}}_{m,t}^{u_k,-})$.
The difference due to $\boldsymbol{x}^-$ is bounded by $L_{+-}\|\boldsymbol{r}_k^-\|_F$, while that due to $\boldsymbol{x}^+$ is bounded by $L_x\|\boldsymbol{r}_k^+\|_F$.
Taking the Frobenius norm and applying the triangle inequality gives
\begin{align}
\|\boldsymbol{r}_{k+1}^+\|_F
&\le \Bigl(1+\frac{L_x}{K}\Bigr)\|\boldsymbol{r}_k^+\|_F
\nonumber\\
&\quad+\frac{1}{K}\|\boldsymbol{e}_{m,t}^{u_k,+}(\eta)\|_F
+\frac{L_{+-}}{K}\|\boldsymbol{r}_k^-\|_F.
\end{align}

Applying the above inequality repeatedly and bounding the velocity residuals as in Eq.~\eqref{eq:masked-endpoint-bound}, with $\mu_{m,t,\min}^+$ replacing $\mu_{m,t,\min}$, yields
\begin{align}
\|\boldsymbol{r}_K^+\|_F
&\le e^{L_x}\biggl[
\frac{\|\boldsymbol{\mu}_{m,t}\|_F}{\mu_{m,t,\min}^+}
\sqrt{\frac{q_{\mathcal{U}}|\mathcal{U}|}{K}
\mathcal{L}_{m,t}(\eta)}
\nonumber\\
&\quad+\Lambda_{m,t}\Delta_{\mathcal{U}}
+\frac{L_{+-}}{K}\sum_{k=1}^{K-1}\|\boldsymbol{r}_k^-\|_F
\biggr].
\end{align}
Compared with Eq.~\eqref{eq:masked-endpoint-bound}, the additional term accounts for the influence of deviations in $\boldsymbol{x}^-$, which the loss does not supervise, during integration.
This term vanishes when $L_{+-}=0$.

\subsection{Coverage-Balanced Loss Aggregation}

\begin{lemma}[Coverage-Balanced Loss Aggregation]
\label{lem:rollout}
For trajectory $m$ and $t\in\mathcal{T}_m$, let $\mathcal{J}_{m,t}=\{t+h : 0\le h<H,\; t+h<t_{\mathrm{end}}\}$ denote the environment steps covered by the chunk predicted at step $t$, let $\mathcal{J}_m=\bigcup_{t\in\mathcal{T}_m}\mathcal{J}_{m,t}$, and let $\omega_{m,s}$ be the number of chunks covering step $s\in\mathcal{J}_m$.
With the mask $[\boldsymbol{\mu}_{m,t}]_{h,i}=\omega_{m,t+h}^{-1/2}$ for $t+h<t_{\mathrm{end}}$ and $0$ otherwise, and the visual-attack weights $\alpha_{m,t}\propto\|\boldsymbol{\mu}_{m,t}\|_F^2$ in \S\ref{sec:velocity-loss}, Eq.~\eqref{eq:overall-loss} equals
\begin{align}
&\mathcal{L}_{\mathrm{vel}}(\eta) = \frac{1}{N_{\mathrm{step}}} \sum_{m=1}^{M}\sum_{s\in\mathcal{J}_m} \nonumber\\
&\qquad\biggl[\frac{1}{\omega_{m,s}|\mathcal{U}| d_a} \sum_{\substack{t\in\mathcal{T}_m\\ s\in\mathcal{J}_{m,t}}} \sum_{u\in\mathcal{U}} \bigl\|\boldsymbol{e}_{m,t,s-t}^{u}(\eta)\bigr\|_2^2 \biggr],
\label{eq:coverage-balanced}
\end{align}
where $N_{\mathrm{step}}=\sum_{m=1}^{M}|\mathcal{J}_m|$ is the total number of covered environment steps and $\boldsymbol{e}_{m,t,h}^{u}(\eta)\in\mathbb{R}^{d_a}$ denotes row $h$ of $\boldsymbol{e}_{m,t}^{u}(\eta)$.
\end{lemma}

\begin{IEEEproof}
For each record $(m,t)$, summing $[\boldsymbol{\mu}_{m,t}]_{h,i}^2$ over all entries gives $\|\boldsymbol{\mu}_{m,t}\|_F^2=d_a\sum_{s\in\mathcal{J}_{m,t}}\omega_{m,s}^{-1}$.
Summing over all records, each step $s\in\mathcal{J}_m$ is counted by $\omega_{m,s}$ chunks, each contributing $\omega_{m,s}^{-1}$, so $\sum_{m,t}\|\boldsymbol{\mu}_{m,t}\|_F^2=d_aN_{\mathrm{step}}$ and $\alpha_{m,t}=\|\boldsymbol{\mu}_{m,t}\|_F^2/(d_aN_{\mathrm{step}})$.
Substituting this into Eq.~\eqref{eq:overall-loss} cancels the factor $\|\boldsymbol{\mu}_{m,t}\|_F^2$ in Eq.~\eqref{eq:query-loss}:
\begin{align}
\mathcal{L}_{\mathrm{vel}}(\eta) &= \frac{1}{|\mathcal{U}| d_a N_{\mathrm{step}}} \sum_{m=1}^{M}\sum_{t\in\mathcal{T}_m}\sum_{u\in\mathcal{U}} \bigl\|\boldsymbol{\mu}_{m,t}\odot\boldsymbol{e}_{m,t}^{u}(\eta)\bigr\|_F^2 \nonumber\\
&= \frac{1}{N_{\mathrm{step}}} \sum_{m=1}^{M}\sum_{t\in\mathcal{T}_m}\sum_{s\in\mathcal{J}_{m,t}} \nonumber\\
&\qquad\biggl[\frac{1}{\omega_{m,s}|\mathcal{U}| d_a} \sum_{u\in\mathcal{U}} \bigl\|\boldsymbol{e}_{m,t,s-t}^{u}(\eta)\bigr\|_2^2 \biggr].
\end{align}
Exchanging the sums over $t$ and $s$ yields Eq.~\eqref{eq:coverage-balanced}, so every covered environment step receives the same weight $1/N_{\mathrm{step}}$, regardless of how many chunks cover it.
\end{IEEEproof}

\section{Print-to-Camera Model Details}
\label{app:print-to-camera-model-details}

This appendix provides further details of the physical sticker visual attack, covering calibration, rendering function, and the simulated physical variations used during optimization.
Calibration settings and variation ranges are given in Appendix~\ref{app:hyperparameters}.

\subsection{Calibration Details}
\label{app:calibration}

Using the black- and white-sheet images introduced in \S\ref{sec:visual-optimization}, we identify the sheet region from their pixel-wise intensity difference.
A pixel $p$ is marked as sheet if the difference exceeds the threshold $\vartheta_{\mathrm{sheet}}$ in any RGB channel:
\begin{equation}
    \boldsymbol{M}_{\mathrm{sheet}}^{(c)}(p) = \mathbb{I}\!\left[
    \max_{\chi\in\{1,2,3\}}
    \bigl[\boldsymbol{I}_{\mathrm{wht}}^{(c)}(p)-\boldsymbol{I}_{\mathrm{blk}}^{(c)}(p)\bigr]_{\chi}
    > \vartheta_{\mathrm{sheet}}
    \right].
    \label{eq:app-sheet-mask}
\end{equation}

\noindent\textbf{Model fitting.}
The print-to-camera model $\operatorname{Print}^{(c)}$ (Eq.~\eqref{eq:print-nominal}) predicts how a printed sticker appears in the image of camera $c$.
After $\boldsymbol{\beta}^{(c)}$ and $\boldsymbol{\gamma}^{(c)}$ are computed from the sheet images, its remaining parameters are learnable and denoted by $\boldsymbol{\kappa}^{(c)}$.
They all belong to the rendering function $\operatorname{Render}^{(c)}$, which has four stages: $\operatorname{Ink}$ uses a color lookup table $\boldsymbol{C}_{\mathrm{lut}}^{(c)}$, $\operatorname{Warp}$ a homography $\boldsymbol{J}^{(c)}$, $\operatorname{Blur}$ two filter kernels $\boldsymbol{\nu}_Y^{(c)}$ and $\boldsymbol{\nu}_C^{(c)}$, and $\operatorname{Tone}$ a set of tone-curve parameters $\boldsymbol{\tau}^{(c)}$.
Appendix~\ref{app:render-function} describes each stage in detail.
To determine $\boldsymbol{\kappa}^{(c)}$, we prepare $n_{\mathrm{cal}}$ color charts $\boldsymbol{S}_{\mathrm{chart},i}$ with different grid sizes and fit the model to their photographs.
Each chart is a regular grid of patches with randomly sampled RGB values.
We first align each chart with its photograph, since their colors can only be compared at matching positions.
The homography $\boldsymbol{J}^{(c)}$ provides this alignment by mapping the four corners of the sheet region in the image to the four corners of the chart.
We compute $\boldsymbol{J}^{(c)}$ from these corner pairs and then refine it on the charts.
For each chart, the model predicts $\hat{\boldsymbol{I}}_{\mathrm{chart},i}^{(c)}=\operatorname{Print}^{(c)}(\boldsymbol{I}_{\mathrm{clean}}^{(c)},\boldsymbol{S}_{\mathrm{chart},i})$.
After alignment, we keep $\boldsymbol{J}^{(c)}$ fixed and fit the remaining parameters with Adam:
\begin{equation}
    \boldsymbol{\kappa}^{(c)}=\operatorname*{arg\,min}_{\boldsymbol{\kappa}\setminus\{\boldsymbol{J}^{(c)}\}}\ \mathcal{L}_{\mathrm{cal}}(\boldsymbol{\kappa}),
    \label{eq:render-argmin}
\end{equation}
where the calibration loss is
\begin{align}
     & \mathcal{L}_{\mathrm{cal}}(\boldsymbol{\kappa}) =
    \frac{1}{3\,n_{\mathrm{cal}}\|\boldsymbol{M}_{\mathrm{sheet}}^{(c)}\|_1}
    \sum_{i=1}^{n_{\mathrm{cal}}}
    \Bigl\|
    \boldsymbol{M}_{\mathrm{sheet}}^{(c)}
    \odot \nonumber \\
     & \quad\sqrt{
    \bigl(\hat{\boldsymbol{I}}_{\mathrm{chart},i}^{(c)}
    -\boldsymbol{I}_{\mathrm{chart},i}^{(c)}\bigr)^2
    +\varsigma^2}
    \Bigr\|_1 \nonumber \\
     & \quad+
    \lambda_{\mathrm{lut}}
    \bigl\|\boldsymbol{C}_{\mathrm{lut}}^{(c)}
    -\boldsymbol{C}_{\mathrm{id}}\bigr\|_F^2.
    \label{eq:render-fit}
\end{align}
The first term measures the color error within the sheet region, and the second keeps $\boldsymbol{C}_{\mathrm{lut}}^{(c)}$ close to the identity lookup table $\boldsymbol{C}_{\mathrm{id}}$, which leaves all colors unchanged.
The square and square root are applied element-wise, $\varsigma$ is a smoothing constant, and $\lambda_{\mathrm{lut}}$ is the regularization weight.

\subsection{Rendering Function}
\label{app:render-function}

\noindent\textbf{Stage 1 ($\operatorname{Ink}$): 3D color LUT and trilinear interpolation.}
This stage maps sticker RGB values to their printed ink appearance.
We use a learnable 3D lookup table (LUT) $\boldsymbol{C}_{\mathrm{lut}}^{(c)}\in[0,1]^{3\times n_{\mathrm{lut}}\times n_{\mathrm{lut}}\times n_{\mathrm{lut}}}$ ($n_{\mathrm{lut}}=5$) to model how the printer jointly maps the three input RGB channels to the printed color.
To avoid boundary clamping and preserve gradients at $0$ and $1$, we slightly move the texture values away from these endpoints:
$\tilde{\boldsymbol{S}}=(1-2\zeta)\boldsymbol{S}+\zeta$, with $\zeta=10^{-3}$.
For each texel $y$, we express its adjusted RGB value in LUT coordinates and decompose
$(n_{\mathrm{lut}}-1)\tilde{\boldsymbol{S}}(y)=\boldsymbol{\iota}_0(y)+\boldsymbol{\varrho}(y)$,
where $\boldsymbol{\iota}_0(y)\in\{0,\dots,n_{\mathrm{lut}}-2\}^3$ is the lower integer lattice corner and $\boldsymbol{\varrho}(y)\in[0,1)^3$ is the fractional offset.
Trilinear interpolation assigns each of the eight surrounding lattice nodes $\boldsymbol{\iota}_0(y)+\boldsymbol{\iota}$, $\boldsymbol{\iota}\in\{0,1\}^3$, a weight $w_{\boldsymbol{\iota}}(y)=\prod_{\chi=1}^{3} \varrho_\chi(y)^{\iota_\chi} \bigl(1-\varrho_\chi(y)\bigr)^{1-\iota_\chi}$.
Their weighted sum gives the ink appearance:
\begin{equation}
    \boldsymbol{Y}_{\mathrm{ink}}^{(c)}(y) = \sum_{\boldsymbol{\iota}\in\{0,1\}^3} w_{\boldsymbol{\iota}}(y)\,\boldsymbol{C}_{\mathrm{lut}}^{(c)}\bigl[\boldsymbol{\iota}_0(y)+\boldsymbol{\iota}\bigr].
    \label{eq:app-render-ink}
\end{equation}

\noindent\textbf{Stage 2 ($\operatorname{Warp}$): Planar homography and subpixel area integration.}
This stage models the geometric projection of the printed sticker onto the camera image.
A planar homography $\boldsymbol{J}^{(c)}\in\mathbb{R}^{3\times 3}$ maps camera pixel coordinates to normalized sticker coordinates in $[-1,1]^2$.
We restrict the projection to the sheet region, expanded by a 24-pixel margin to accommodate placement jitter.
We sample each camera pixel $p$ at $n_{\mathrm{sub}}\times n_{\mathrm{sub}}$ subpixel centers ($n_{\mathrm{sub}}=4$), whose homogeneous coordinates are denoted by $\{\boldsymbol{p}_{p,r}\}_{r=1}^{n_{\mathrm{sub}}^2}\subset\mathbb{R}^3$.
Mapping each center by $\boldsymbol{J}^{(c)}$ and normalizing by its third coordinate (perspective division) gives the sticker sampling coordinate $\hat{\boldsymbol{p}}_{p,r}$, over which we average the ink appearance:
\begin{equation}
    \boldsymbol{Y}_{\mathrm{warp}}^{(c)}(p) = \frac{1}{n_{\mathrm{sub}}^2}\sum_{r=1}^{n_{\mathrm{sub}}^2}
    \boldsymbol{Y}_{\mathrm{ink}}^{(c)}\bigl(\hat{\boldsymbol{p}}_{p,r}\bigr),
    \label{eq:app-render-proj}
\end{equation}
with $\boldsymbol{Y}_{\mathrm{warp}}^{(c)}(p)=\mathbf{0}$ outside this expanded region.
On the real robot, the wide-angle lens makes straight lines appear slightly curved, which a homography cannot represent.
We therefore shift the subpixel centers by a small, smoothly varying offset before applying $\boldsymbol{J}^{(c)}$.
The offset is interpolated from a $4\times5$ grid and fitted on the same color charts.
In simulation, we replace the subpixel averaging in Eq.~\eqref{eq:app-render-proj} with bilinear sampling of a blurred copy of the ink appearance mixed with its half-resolution version, which gives a lower chart error.
The blur width and mixing weights are also fitted.

\noindent\textbf{Stage 3 ($\operatorname{Blur}$): YCbCr filtering and chroma subsampling.}
This stage models lens blur, in-camera sharpening, and chroma subsampling.
We convert the warped image $\boldsymbol{Y}_{\mathrm{warp}}^{(c)}$ to $\mathrm{YC_bC_r}$ using the fixed JPEG conversion matrix:
\begin{equation}
    \boldsymbol{C}_{\mathrm{ycc}}=\begin{bmatrix}
        \phantom{-}0.299 & \phantom{-}0.587 & \phantom{-}0.114 \\
        -0.168736        & -0.331264        & \phantom{-}0.5   \\
        \phantom{-}0.5   & -0.418688        & -0.081312
    \end{bmatrix}.
    \label{eq:app-ycc-matrix}
\end{equation}
We filter the luma $Y_{\mathrm{lum}}^{(c)}=[\boldsymbol{C}_{\mathrm{ycc}}\boldsymbol{Y}_{\mathrm{warp}}^{(c)}]_1$ and chroma $\boldsymbol{Y}_{\mathrm{chr}}^{(c)}=[\boldsymbol{C}_{\mathrm{ycc}}\boldsymbol{Y}_{\mathrm{warp}}^{(c)}]_{2:3}$ separately and convert them back to RGB:
\begin{equation}
    \boldsymbol{Y}_{\mathrm{blur}}^{(c)}
    = \boldsymbol{C}_{\mathrm{ycc}}^{-1}
    \begin{bmatrix}
        Y_{\mathrm{lum}}^{(c)} * \boldsymbol{\nu}_Y^{(c)} \\
        \operatorname{Up}_2\!\bigl(\operatorname{Down}_2(\boldsymbol{Y}_{\mathrm{chr}}^{(c)})\bigr) * \boldsymbol{\nu}_C^{(c)}
    \end{bmatrix},
    \label{eq:app-render-ycc}
\end{equation}
where $*$ denotes 2D convolution with replicate padding, and $\boldsymbol{\nu}_Y^{(c)}\in\mathbb{R}^{7\times 7}$ and $\boldsymbol{\nu}_C^{(c)}\in\mathbb{R}^{9\times 9}$ are learnable kernels applied to the luma and each chroma channel, respectively.
$\operatorname{Down}_2$ and $\operatorname{Up}_2$ denote $2\times 2$ average pooling and bilinear upsampling for optional $4{:}2{:}0$ chroma subsampling, enabled when it reduces chart reconstruction error and otherwise replaced by identity mappings.
Both kernels start as centered unit impulses.

\noindent\textbf{Stage 4 ($\operatorname{Tone}$): Per-channel tone curves.}
This stage models the camera's nonlinear tone response.
Each RGB channel $\chi\in\{1,2,3\}$ uses a monotone piecewise-linear curve with $n_{\mathrm{knot}}=16$ uniform intervals over $[0,1]$, parameterized by learnable increments $\boldsymbol{\tau}^{(c)}\in\mathbb{R}^{3\times n_{\mathrm{knot}}}$.
We set the initial knot value to $\tilde{\tau}_{\chi,0}^{(c)}=0$ and obtain the remaining knot values ($\iota=1,\ldots,n_{\mathrm{knot}}$) by summing positive increments:
\begin{equation}
    \tilde{\tau}_{\chi,\iota}^{(c)} = \frac{1}{n_{\mathrm{knot}}}\sum_{r=1}^{\iota}\operatorname{softplus}\bigl(\tau_{\chi,r}^{(c)} + \ln(e-1)\bigr).
    \label{eq:app-tone-knots}
\end{equation}
The shift $\ln(e-1)$ ensures that $\boldsymbol{\tau}^{(c)}=\mathbf{0}$ yields the identity curve.
For each pixel $p$ and channel $\chi$, we clamp Stage 3's blurred value to $[0,1]$, obtaining $\tilde{y}_{p,\chi}=\operatorname{clip}_{[0,1]}([\boldsymbol{Y}_{\mathrm{blur}}^{(c)}(p)]_\chi)$.
Its interval index is $\iota=\min\bigl(\lfloor n_{\mathrm{knot}}\tilde{y}_{p,\chi}\rfloor,n_{\mathrm{knot}}-1\bigr)$.
Linear interpolation between adjacent knots gives the output:
\begin{equation}
    \bigl[\operatorname{Render}^{(c)}(\boldsymbol{S})\bigr]_\chi(p) = \tilde{\tau}_{\chi,\iota}^{(c)} + \bigl(n_{\mathrm{knot}}\tilde{y}_{p,\chi} - \iota\bigr)\bigl(\tilde{\tau}_{\chi,\iota+1}^{(c)} - \tilde{\tau}_{\chi,\iota}^{(c)}\bigr).
    \label{eq:app-render-tone}
\end{equation}

\subsection{Physical Variations}
\label{app:phys-eot}

During sticker optimization, we independently sample physical variations $\xi_{\mathrm{phys}}$ for each record $(m,t)$ (Eq.~\eqref{eq:sticker-rendering}).
For geometric variations, the sticker is shifted along each image axis, rotated, and scaled about the sheet center, with $\boldsymbol{\beta}^{(c)}$ and $\boldsymbol{\gamma}^{(c)}$ transformed accordingly.
For photometric variations, we scale the blur width in Stage 2 by $e^{\xi_{\mathrm{blur}}}$ and change the sticker appearance to $(1+\xi_{\mathrm{gain}})\,\boldsymbol{\gamma}^{(c)}\odot\operatorname{Render}^{(c)}(\boldsymbol{S})+\xi_{\mathrm{bias}}\,\boldsymbol{M}_{\mathrm{stk}}^{(c)}$, where $\boldsymbol{M}_{\mathrm{stk}}^{(c)}$ is the channel-averaged $\boldsymbol{\gamma}^{(c)}$ normalized by its maximum.
Since no blur width is fitted on the real robot, we apply $\xi_{\mathrm{blur}}$ to a nominal width of $0.5$ pixels, and negative values leave the blur unchanged.
We also add sensor noise and clip the result to $[0,1]$.
Setting $\xi_{\mathrm{phys}}=\mathbf{0}$ recovers Eq.~\eqref{eq:print-nominal}.

On the real robot, we add three variations that arise with real paper and cameras.
First, since paper does not lie perfectly flat, we bend the sticker texture smoothly, using a $3\times4$ grid of random offsets.
Second, we change the exposure of the whole image.
Third, we add grayscale noise to the sticker region only, to account for fine-grained appearance variations.
For the other variations, we use wider ranges than in simulation to account for greater variability in the real world.
All ranges are listed in Table~\ref{tab:app-sticker-settings} in Appendix~\ref{app:hyperparameters}.

\section{Simulation and Real-World Tasks}
\label{app:tasks}

\begin{figure*}[!t]
    \centering
    \includegraphics[width=\textwidth]{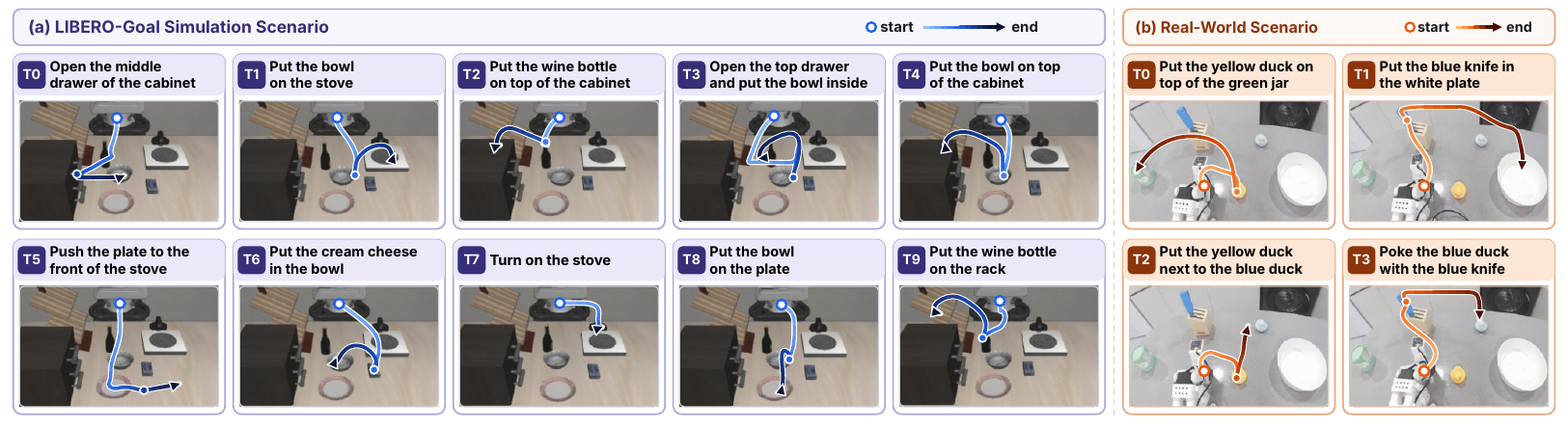}
    \caption{Overview of the 10 LIBERO-Goal simulation tasks ($T_0\text{--}T_9$, left) and 4 real-world manipulation tasks ($T_0\text{--}T_3$, right), showing each task's instruction $\ell$ and end-effector trajectory. Trajectory color darkens from the initial pose (\texttt{start}, hollow circle) to goal completion (\texttt{end}, arrowhead).}
    \label{fig:libero-tasks}
\end{figure*}

Figure~\ref{fig:libero-tasks} shows the instruction and end-effector trajectory of each evaluated task.
In simulation, we use all 10 LIBERO-Goal tasks~\cite{liu2023libero}, which share the same scene.
We extend the LIBERO evaluation to check the success conditions of the original and target tasks simultaneously during each rollout.
Each cell in Figure~\ref{fig:liberogoal-90-heatmaps} reports the results over 50 rollouts.
On the real robot, we use four tabletop tasks, which are performed by a 6-DoF SO-101 arm and also share the same scene.

The VLA models are trained on the LIBERO training set covering all 40 tasks in simulation, and on demonstrations of the four tasks on the real robot.
Starting from pretrained weights, we fine-tune only the action head, so that its gradients do not degrade the VLM's pretrained knowledge~\cite{driess2025knowledge}.

\section{Evaluated VLA Model Architectures}
\label{app:models}

We evaluate four flow-matching VLA models: SmolVLA~\cite{shukor2025smolvla}, $\pi_0$~\cite{black2025pi0}, $\pi_{0.5}$~\cite{black2025pi05}, and GR00T N1.7~\cite{nvidia2026gr00tn17}.
Table~\ref{tab:app-models} lists their main specifications.
All four consist of a VLM backbone $\phi$ and an action head $\psi$ (\S\ref{sec:vla}), but they differ in the following four aspects.

\begin{table}[!t]
    \centering
    \caption{Specifications of the evaluated VLA models.}
    \label{tab:app-models}
    \footnotesize
    \setlength{\tabcolsep}{3pt}
    \begin{tabular*}{\columnwidth}{@{\extracolsep{\fill}}lccc@{}}
        \toprule
                              & SmolVLA         & $\pi_0$ / $\pi_{0.5}$ & GR00T N1.7      \\
        \midrule
        Parameters            & 0.45B           & 3.3B                  & 3.0B            \\
        VLM backbone          & SmolVLM2-500M   & PaliGemma-3B          & Qwen3-VL        \\
        VLM layers            & 16              & 18                    & 16              \\
        Action-head layers    & 16              & 18                    & 32              \\
        Image resolution      & $512^2$         & $224^2$               & $256^2$         \\
        Vision tokens         & $2{\times}64$   & $2{\times}256$        & $2{\times}64$   \\
        Vocabulary size       & 49k             & 257k                  & 151k            \\
        $H/n_{\mathrm{act}}/K$ & 50/10/10       & 50/10/10              & 16/8/4          \\
        \bottomrule
    \end{tabular*}
\end{table}

\noindent\textbf{Action-head conditioning.}
In SmolVLA, $\pi_0$, and $\pi_{0.5}$, each action-head layer reads the cached keys and values of the VLM layer at the same depth.
$\pi_0$ and $\pi_{0.5}$ use joint attention in every layer, whereas SmolVLA alternates between joint attention and cross-attention.
GR00T N1.7 instead takes the hidden states of the 16th VLM layer and passes them through a four-layer self-attention module.
The cross-attention blocks of its action head then alternate between the resulting text and image tokens.

\noindent\textbf{Robot state.}
SmolVLA feeds the robot state $\boldsymbol{Q}_t$ to the VLM after the image and text tokens.
$\pi_0$ and GR00T N1.7 feed it to the action head, before the noisy action chunk.
$\pi_{0.5}$ discretizes each state dimension into 256 bins and writes the bin indices into the text prompt.

\noindent\textbf{Flow time.}
All models use $K$ uniformly spaced flow times $u_k=k/K$, with $K$ listed in Table~\ref{tab:app-models}.
SmolVLA and $\pi_0$ combine the embedding of $u$ with the noisy action chunk at the input of the action head.
$\pi_{0.5}$ instead uses it to modulate the normalization layers throughout the action head, and GR00T N1.7 does both.

\noindent\textbf{Tokenization.}
GR00T N1.7 places the instruction in a chat template, whereas the other three models do not.
Its vocabulary also covers multiple languages, and Chinese tokens appear in the adversarial prefixes found for this model (\S\ref{sec:eval-analysis}).

\section{Fixed Hyperparameters}
\label{app:hyperparameters}

\begin{table}[!t]
    \centering
    \caption{Settings of physical sticker attacks.}
    \label{tab:app-sticker-settings}
    \footnotesize
    \begin{tabular*}{\columnwidth}{@{\extracolsep{\fill}}lcc@{}}
        \toprule
        & Simulation & Real robot \\
        \midrule
        \multicolumn{3}{@{}l}{\textit{Calibration}} \\
        Color charts $n_{\mathrm{cal}}$ & 2 & 6 \\
        \midrule
        \multicolumn{3}{@{}l}{\textit{Sticker optimization}} \\
        Learning rate & 0.02 & 0.05 \\
        Iterations & 600 & 3000 \\
        \midrule
        \multicolumn{3}{@{}l}{\textit{Physical variations}} \\
        Shift (pixels) & $\pm 0.5$ & $\pm 2$ \\
        Rotation & $\pm 0.5^\circ$ & $\pm 1^\circ$ \\
        Scale & $\pm 1\%$ & $\pm 2\%$ \\
        Blur $\xi_{\mathrm{blur}}$ & $\pm 0.2$ & $\pm 0.3$ \\
        Gain $\xi_{\mathrm{gain}}$ & $\pm 0.05$ & $\pm 0.1$ \\
        Bias $\xi_{\mathrm{bias}}$ & $\pm 0.01$ & $\pm 0.02$ \\
        Sensor noise (std.) & 0.005 & 0.01 \\
        Paper bending (pixels) & -- & $\pm 1$ \\
        Exposure & -- & $\pm 5\%$ \\
        Grayscale noise (std.) & -- & 0.12 \\
        \bottomrule
    \end{tabular*}
\end{table}

SmolVLA, $\pi_0$, and $\pi_{0.5}$ use $\mathcal{U}=\mathcal{U}_{\mathrm{pre}}=\{0,0.3,0.7\}$ and $\mathcal{U}_{\mathrm{grad}}=\{0,0.2,0.4,0.6,0.8\}$; GR00T N1.7 uses $\mathcal{U}=\mathcal{U}_{\mathrm{grad}}=\{0,0.25,0.5,0.75\}$ and $\mathcal{U}_{\mathrm{pre}}=\{0.5\}$; all models rerank over the full $K$-step grid $\mathcal{U}_{\mathrm{re}}=\{u_k\}_{k=0}^{K-1}$.
Table~\ref{tab:app-sticker-settings} lists the settings of physical sticker attacks in simulation and on the real robot.
For physical variations (Appendix~\ref{app:phys-eot}), it gives the range from which each variation is sampled; a dash means that the variation is not used.
The $n_{\mathrm{cal}}$ color charts have $32\times32$ and $64\times64$ patches in simulation, and $25\times17$, $50\times34$, and $100\times68$ patches on the real robot (two charts each, on a $200\times136$\,mm sheet).
Simulation and the real robot both use $\vartheta_{\mathrm{sheet}}=0.08$, $\varsigma=1/255$, and $\lambda_{\mathrm{lut}}=2.7\times10^{-7}$ for calibration.
Language search keeps $n_{\mathrm{top}}=256$ tokens per position, samples $|\mathcal{S}_{\mathrm{prerank}}|=32$ candidates replacing up to $n_{\mathrm{mut}}=4$ tokens ($\lambda_{\mathrm{mut}}=0.07$), pre-ranks on $n_{\mathrm{pre}}=4$ records, and reranks $|\mathcal{S}_{\mathrm{rerank}}|=6$ candidates.

\end{document}